\documentclass[12pt,notitlepage,aps,preprintnumbers,superscriptaddress,nofootinbib,aps,prd,floatfix]{revtex4-1}
\pdfoutput=1
\usepackage{graphicx}
\usepackage{dcolumn}
\usepackage{bm}
\usepackage{slashed}
\usepackage{physics}
\usepackage{extarrows}
\usepackage{multirow,array}
\usepackage{amsmath,amssymb,physics}
\usepackage{subfigure,rotating}
\usepackage{enumitem}
\setlist{nolistsep}
\usepackage{xcolor}
\usepackage{url}
\usepackage{slashed}
\usepackage{hyperref}
\definecolor{nicered}{rgb}{0.5,0.,0.}
\definecolor{nicegreen}{rgb}{0.,0.5,0.}
\definecolor{niceblue}{rgb}{0.,0.,0.5}
\hypersetup{colorlinks,citecolor=nicegreen,linkcolor=nicered,urlcolor=niceblue}
\usepackage{orcidlink}
\usepackage{braket}
\usepackage{colortbl}
\usepackage{gensymb}

\usepackage{geometry}
\usepackage{comment}
\newcommand{\calO}{\mathcal{O}}

\begin{document}
\preprint{MSUHEP-26-016}
\title{Heavy-quark dynamic treatments in deep inelastic scattering at three-loop accuracy}
\author{Yao Fu\,\orcidlink{0000-0002-7370-7395}}
\email{fuyao3@msu.edu}
\affiliation{Department of Physics and Astronomy, Michigan State University, East Lansing, MI 48824, USA\looseness=-1}
\author{Marco Guzzi\,\orcidlink{0000-0003-3430-2691}}
\email{mguzzi@kennesaw.edu}
\affiliation{Department of Physics, Kennesaw State University, Kennesaw, GA 30144, USA}
\author{Pavel Nadolsky\,\orcidlink{0000-0003-3732-0860}}
\email{nadolsky@msu.edu}
\affiliation{Department of Physics and Astronomy, Michigan State University, East Lansing, MI 48824, USA\looseness=-1}
\author{Tanishq Sharma\,\orcidlink{0000-0001-9371-902X}}
\email{shar1157@msu.edu}
\affiliation{Department of Physics and Astronomy, Michigan State University, East Lansing, MI 48824, USA\looseness=-1}
\author{Keping Xie\,\orcidlink{0000-0003-4261-3393}}
\email{xiekepi1@msu.edu}
\affiliation{Department of Physics and Astronomy, Michigan State University, East Lansing, MI 48824, USA\looseness=-1}
\affiliation{State Key Laboratory of Dark Matter Physics, Tsung-Dao Lee Institute \& School of Physics and Astronomy, Shanghai Jiao Tong University, Shanghai 201210, China\looseness=-1}
\affiliation{Key Laboratory for Particle Astrophysics and Cosmology (MOE) \& Shanghai Key Laboratory for Particle Physics and Cosmology, Shanghai Jiao Tong University, Shanghai 200240, China\looseness=-1}
\author{C.-P. Yuan\,\orcidlink{0000-0003-3988-5048}}
\email{yuanch@msu.edu}
\affiliation{Department of Physics and Astronomy, Michigan State University, East Lansing, MI 48824, USA\looseness=-1}

\date{\today}
\begin{abstract}
We present a realization of the SACOT-$\chi$ general-mass variable-flavor-number (GMVFN) scheme for neutral-current deep inelastic scattering at partial next-to-next-to-next-to-leading order (pN$^3$LO) in QCD. The construction combines massless coefficient functions and heavy-quark operator matrix elements through $\mathcal{O}(\alpha_s^3)$ with approximate massive flavor-creation coefficient functions, obtained by matching between their known threshold, high-energy, and large-$Q^2$ limits. Flavor-excitation and subtraction contributions are
organized in terms of subtraction and residual heavy-quark parton distributions, which simplifies the numerical implementation. We study the charm structure functions $F_{2,c}$ and $F_{L,c}$ and show that the results interpolate between the fixed-flavor-number scheme near the heavy-quark threshold and the zero-mass scheme at $Q^2\gg m_h^2$. With the
$\overline{\rm MS}$ charm mass, the dependence of $F_{2,c}$ on the rescaling variable at pN$^3$LO is largely reduced.
\end{abstract}

\maketitle
\tableofcontents

\section{Introduction}

Deep inelastic scattering (DIS) of leptons off nucleons is a cornerstone of precision tests of QCD and a primary source of information on collinear parton
distribution functions (PDFs). The HERA inclusive and heavy-flavor
data~\cite{H1:2015ubc,H1:2018flt} remain central to global QCD
analyses~\cite{Hou:2019efy,Bailey:2020ooq,NNPDF:2021njg,Ablat:2024muy}. The
standard perturbative accuracy of these analyses is next-to-next-to-leading order (NNLO) in the strong coupling $\alpha_s$~\cite{dEnterria:2022hzv}, and the first determinations at
approximate next-to-next-to-next-to-leading order (aN$^3$LO) are now
available~\cite{McGowan:2022nag,NNPDF:2024nan}.

At this level of accuracy, the effects of the heavy-quark (HQ) mass cannot be neglected, particularly close to the production threshold, where the available phase space is suppressed by the HQ mass $m_h$. When the momentum transfer $Q$ is much larger than $m_h$ ($Q^2\gg m_h^2$), collinear HQ pair production generates logarithms $\ln(Q^2/m_h^2)$ that can spoil the convergence of the fixed-order expansion. The impact of these effects can be comparable to that of the NNLO and N$^3$LO corrections themselves. Global PDF analyses, which combine data over a wide range of energies, therefore require a factorization scheme that retains the mass dependence near the threshold and resums the collinear logarithms at high $Q$ by varying the number of active quark flavors.

General-mass variable-flavor-number (GMVFN) schemes provide such a framework. They build on the decoupling theorem of Appelquist and
Carazzone~\cite{Appelquist:1974tg} and on the renormalization scheme of Collins, Wilczek, and Zee~\cite{Collins:1978wz}. Several GMVFN schemes have been
proposed~\cite{Aivazis:1993kh,Aivazis:1993pi,Buza:1996wv,Thorne:1997ga,Collins:1998rz,Cacciari:1998it,Tung:2001mv,Kramer:2000hn,Kniehl:2004fy,Kniehl:2005mk,Alekhin:2009ni,Forte:2010ta,Guzzi:2011ew,Stavreva:2012bs,Kusina:2013slm,Ablinger:2026xza}.
They interpolate between the fixed-flavor-number (FFN) scheme, in which the HQ mass dependence is fully retained, and the zero-mass (ZM) VFN scheme, in which all active quarks are treated as massless.

Many of the ingredients needed to extend these schemes to $\mathcal{O}(\alpha_s^3)$ have recently become available. The massless coefficient functions for DIS by photon exchange are known at this perturbative order~\cite{Moch:2004xu,Vermaseren:2005qc}. The calculation of the three-loop massive operator matrix elements (OMEs) has been
completed, including the
single-mass~\cite{Ablinger:2024xtt,Ablinger:2024qxg,Ablinger:2025joi,Behring:2025avs}
and two-mass~\cite{Ablinger:2025nnq} contributions, and the single-mass
heavy-flavor corrections to $F_2$ are available in the limit $Q^2\gg m_h^2$~\cite{Ablinger:2025awb}. The four-loop splitting functions are known exactly in both the non-singlet~\cite{Gehrmann:2026qbl,Moch:2026qsw} and singlet~\cite{Gehrmann:2026tic,Gehrmann:2026dai} sectors.
In this work, we use the exact results in both sectors, as implemented in the
$x$-space evolution code \texttt{Candia-v2}~\cite{Hampson:2025pvi,Hampson:2026yso} as well as results from the \texttt{Hoppet}~\cite{Karlberg:2025hxk} and \texttt{Apfel++}~\cite{Bertone:2017gds} evolution packages. The principal missing ingredient is the full mass dependence of the
$\mathcal{O}(\alpha_s^3)$ heavy-flavor coefficient functions, which are known only
in specific kinematic limits and must otherwise be
approximated~\cite{Kawamura:2012cr,Alekhin:2017kpj,Laurenti:2021akt,Barontini:2026drp}.
Progress towards exact results has been made through Mellin moments with full mass dependence~\cite{Klann:2026svr,Klann:2026kzd,Klann:2026zuu}. 

Throughout this work, we refer to the resulting accuracy as ``partial'' N$^3$LO (pN$^3$LO) because these coefficient functions are known only approximately.

Among the GMVFN schemes, a general paradigm called ``the simplified Aivazis--Collins--Olness--Tung scheme with Massive Phase Space'' (SACOT-MPS) is applicable to evaluate massive quark contributions both at lepton-hadron and hadron-hadron colliders \cite{Guzzi:2024can}. In DIS, two realizations of this paradigm are known as the ``SACOT scheme with $\chi$ rescaling'' (SACOT-$\chi$)~\cite{Tung:2001mv} and the SACOT-$m_T$ scheme~\cite{Helenius:2018uul,Helenius:2023wkn}. 
In this work, we extend the SACOT-$\chi$ scheme to pN$^3$LO for neutral-current DIS. The scheme belongs to the ACOT family~\cite{Aivazis:1993kh,Aivazis:1993pi}. NNLO realizations have been presented for neutral-current~\cite{Guzzi:2011ew} and
charged-current~\cite{Gao:2021fle} DIS. Higher-order corrections in the ACOT scheme were previously estimated through N$^3$LO in Ref.~\cite{Stavreva:2012bs} by
combining the exact NLO calculation with massless coefficient functions and a slow-rescaling prescription.
Here, we instead construct the $\mathcal{O}(\alpha_s^3)$ contributions explicitly,
using the three-loop OMEs in the subtraction terms and approximate massive coefficient functions in the flavor-creation (FC) channels~\cite{Kawamura:2012cr,Alekhin:2017kpj,Laurenti:2021akt,Barontini:2026drp}.
We also formulate the calculation in terms of subtraction and residual HQ PDFs, which were applied to proton--proton collisions in Ref.~\cite{Guzzi:2024can} and
simplify the numerical implementation. We focus on the charm contributions to the structure functions $F_2$ and $F_L$. Preliminary results of this study were presented in Ref.~\cite{Guzzi:2026ktp}.

This paper is organized as follows. Section~\ref{sec:Theory-framework} presents the
theoretical framework, including the change of the number of active flavors and the definition of the heavy-quark mass. In Sec.~\ref{sec:Fheavy}, we construct the heavy-quark components $F_h$ and $F_l$ in the SACOT-$\chi$ scheme through $\mathcal{O}(\alpha_s^3)$.
Section~\ref{sec:residual-PDFs} reformulates the results in terms of subtraction and residual PDFs. The approximate massive coefficient functions and their implementation are
discussed in Sec.~\ref{sec:approx-matching}, and phenomenological applications are presented in Sec.~\ref{Pheno-results}.

\section{SACOT-$\chi$ theoretical framework}
\label{sec:Theory-framework}

This section extends the SACOT-$\chi$ construction of Ref.~\cite{Guzzi:2011ew} to
$\mathcal{O}(\alpha_s^3)$ and we closely follow the notation of that work. We summarize only the elements needed and emphasize the features that are new at three loops.

Let $F(x,Q)$ denote either $F_2$ or $F_L$ in neutral-current DIS mediated by
photon exchange. Up to power-suppressed terms, it
factorizes~\cite{Collins:1998rz} as
\begin{equation}
\label{Ffactorization}
\begin{aligned}
F(x,Q) &= \sum_{i=1}^{N_f^{fs}} e_i^2 \sum_{a=0}^{N_f}
\int_x^1\frac{d\xi}{\xi}\,
C_{i,a}\!\left(\frac{x}{\xi},\frac{Q}{\mu},\frac{m_h}{\mu},\alpha_s(\mu)\right)
\Phi_{a/p}(\xi,\mu) \\
&\equiv \sum_{i=1}^{N_f^{fs}} e_i^2 \sum_{a=0}^{N_f}
\left[C_{i,a}\otimes\Phi_{a/p}\right](x,Q),
\end{aligned}
\end{equation}
where $C_{i,a}$ is the Wilson coefficient function for a parton $a$ and a struck quark of flavor $i$ and charge $e_i$, and $\Phi_{a/p}(\xi,\mu)$ is the PDF of parton
$a$ in the proton at the factorization scale $\mu$. The gluon corresponds to $a=0$ and the quarks to $a=1,\dots,N_f$, with quark and antiquark contributions summed
implicitly. We distinguish two flavor numbers~\cite{Tung:2006tb}. The number $N_f^{fs}$ counts
the flavors that can be produced at the available photon--proton energy
$W\simeq Q\sqrt{1/x-1}$, so that a heavy flavor $h$ contributes only for
$W > 2m_h$. The number $N_f$ of active flavors in $\alpha_s$ and in the PDFs is instead a choice of renormalization and factorization scheme, usually changed when the scale crosses a heavy-quark mass. The two numbers generally differ.

Two features of Eq.~(\ref{Ffactorization}) require care at $\mathcal{O}(\alpha_s^3)$.
First, diagrams in which the two photons of the squared amplitude couple to different quark lines appear at this order~\cite{Vermaseren:2005qc}. They are
proportional to $e_i e_j$ rather than $e_i^2$, and add to Eq.~(\ref{Ffactorization}) a term of the form
\begin{equation}
\label{fl11}
\Delta F_{q/g}(x,Q) = a_s^3 \sum_{i,j} e_i e_j \sum_a
\left[C^{(3)}_{ij,a}\otimes\Phi_{a/p}\right](x,Q) + \mathcal{O}(a_s^4),
\qquad a_s\equiv\frac{\alpha_s(\mu,N_f)}{4\pi},
\end{equation}
where either $q$ or $g$ can appear in the initial state, based on the topologies illustrated in Fig.~1 of Ref.~\cite{Vermaseren:2005qc}.
The assignment of these terms to the light- and heavy-quark components of $F$ and their role in the GMVFN calculation are discussed in Sec.~\ref{sec:Fheavy}.

Second, the heavy-quark and antiquark PDFs are no longer identical, because their
OMEs differ starting at three loops~\cite{Behring:2025avs}. The coefficient functions for photon exchange remain equal for quarks and antiquarks by
charge-conjugation symmetry, so $F_2$ and $F_L$ depend only on the sum of the two.

The coefficient functions follow from applying the factorization formula to a
partonic target $b$,
\begin{equation}
\label{Fib}
F_{i,b}(\widehat{x},Q)=\sum_{a=0}^{N_f}
\left[C_{i,a}\otimes\Phi_{a/b}\right](\widehat{x},Q),
\end{equation}
where $\widehat{x}=x/\xi$ and $\Phi_{a/b}$ is the PDF of parton $a$ in the partonic
target $b$. In the $\overline{\rm MS}$ scheme, the parton-level PDFs
$\Phi_{a/b}$ can be expanded in $a_s$ in terms of the operator matrix elements
(OMEs) $A^{(k)}_{ab}$,
\begin{equation}
\label{PhiPert}
\Phi_{a/b}(\xi,\mu)=\delta_{ab}\,\delta(1-\xi)+a_s A^{(1)}_{ab}(\xi)
+a_s^2 A^{(2)}_{ab}(\xi)+a_s^3 A^{(3)}_{ab}(\xi)+\mathcal{O}(a_s^4),
\end{equation}
where $A^{(0)}_{ab}(\xi)=\delta_{ab}\,\delta(1-\xi)$ and the dependence of the OMEs on
$\mu$ and $m_h$ is not shown. The partonic structure functions and the coefficient
functions are expanded in the same way
\begin{equation}
\label{FibPert}
F_{i,b}=\sum_{k\ge0}a_s^k F^{(k)}_{i,b},\qquad
C_{i,a}=\sum_{k\ge0}a_s^k C^{(k)}_{i,a}.
\end{equation}
Solving Eq.~(\ref{Fib}) order by
order gives
\begin{equation}
\label{coef1}
C^{(k)}_{i,b}=F^{(k)}_{i,b}-\sum_{p=0}^{k-1}\sum_{a}
C^{(p)}_{i,a}\otimes A^{(k-p)}_{ab},
\end{equation}
which at third order reads
\begin{equation}
\label{coef3}
C^{(3)}_{i,b}=F^{(3)}_{i,b}-\sum_a\left[
C^{(0)}_{i,a}\otimes A^{(3)}_{ab}
+C^{(1)}_{i,a}\otimes A^{(2)}_{ab}
+C^{(2)}_{i,a}\otimes A^{(1)}_{ab}\right].
\end{equation}

\subsection{Massless and massive operator matrix elements}

The OMEs in Eq.~(\ref{coef1}) are of two kinds. When only massless partons are
involved, $A^{(n)}_{ab}$ contains the collinear singularities, which appear as
poles in $1/\epsilon$ in dimensional regularization. When a heavy quark $h$ is
produced from a massless parton $j$, its mass regulates the collinear region, and
the OME is a finite polynomial in the mass logarithm,
\begin{equation}
\label{massive-OMEs}
A^{(n)}_{hj}\!\left(\xi,\frac{\mu^2}{m_h^2}\right)=
\sum_{\ell=0}^{n}\ln^{\ell}\!\left(\frac{\mu^2}{m_h^2}\right)a^{(n,\ell)}_{hj}(\xi).
\end{equation}
At lowest order,
\begin{equation}
\label{A1hg}
A^{(1)}_{hg}(\xi)=2\,T_F\left[\xi^2+(1-\xi)^2\right]\ln\frac{\mu^2}{m_h^2},
\qquad T_F=\frac12,
\end{equation}
for the quark $h$ alone, with an equal contribution from $\bar h$. The two-loop
functions are given in
Refs.~\cite{Buza:1995ie,Buza:1996wv,Bierenbaum:2007dm,Bierenbaum:2007qe,Bierenbaum:2008yu,Bierenbaum:2009zt}.
The three-loop functions are given in
Refs.~\cite{Ablinger:2010ty,Blumlein:2012vq,Ablinger:2012qm,transitionAqg,Behring:2014eya,Ablinger:2014uka,Ablinger:2014tla,Ablinger:2014vwa,Ablinger:2014nga,Ablinger:2022wbb,Ablinger:2023ahe,Ablinger:2024xtt,Ablinger:2024qxg,Ablinger:2025joi,Behring:2025avs}
for a single heavy-quark mass, and in
Refs.~\cite{Ablinger:2017err,Ablinger:2017xml,Ablinger:2018brx,Ablinger:2025nnq} for
two different masses.
In this work, we retain only the single-mass contributions. The two-mass
contributions, which involve both charm and bottom quarks and whose calculation was
completed only recently, will be included in a future study.

It is convenient to carry out the subtraction in two steps. The massless collinear
poles are removed first, which defines the infrared-safe functions
\begin{equation}
\label{FibHat}
\widehat{F}^{(k)}_{i,b}=F^{(k)}_{i,b}-\sum_{p=0}^{k-1}\,
\sum_{a\,\neq\,h}\widehat{F}^{(p)}_{i,a}\otimes A^{(k-p)}_{ab}.
\end{equation}
The remaining terms, with $a=h$, remove the mass logarithms that are resummed in
the heavy-quark PDF
\begin{equation}
\label{CfromFhat}
C^{(k)}_{i,b}=\widehat{F}^{(k)}_{i,b}-\sum_{p=0}^{k-1}
C^{(p)}_{i,h}\otimes A^{(k-p)}_{hb}.
\end{equation}
In Eq.~(\ref{FibHat}), the OMEs with $a\neq h$ denote only the massless collinear
contributions. The OMEs $A_{hb}$ in Eq.~(\ref{CfromFhat}) are the finite functions of
Eq.~(\ref{massive-OMEs}), from which the massless poles have also been removed. Virtual heavy-quark loops also generate finite OMEs between light
partons, $A_{gg,h}$ and $A_{gq,h}$. We include their effect through the change of
the number of active flavors discussed in Sec.~\ref{sec:Nf-matching}.
The function $\widehat{F}^{(k)}_{i,b}$ is free of poles but retains powers of
$\ln(Q^2/m_h^2)$ at $Q^2\gg m_h^2$, whereas $C^{(k)}_{i,b}$ is finite in the limit
$m_h\to0$.

\subsection{Transition from \texorpdfstring{$N_f$}{Nf} to \texorpdfstring{$N_f+1$}{Nf+1} active flavors}
\label{sec:Nf-matching}

At a given scale $\mu$, all terms of the SACOT-$\chi$ calculation must be evaluated with the same coupling and PDFs. In this subsection, $N_f$ denotes the number of light flavors,
so that $N_f+1$ flavors are active above the threshold of the heavy quark $h$. The
massive coefficient functions $\widehat{F}^{(k)}_{h,b}$ are computed with
$a_s^{(N_f)}$ and $N_f$-flavor PDFs, and the OMEs with $a_s^{(N_f+1)}$ acting on
$N_f$-flavor PDFs~\cite{Bierenbaum:2009zt,Behring:2014eya}. Both must be re-expressed
in terms of the $(N_f+1)$-flavor coupling and PDFs.

For a heavy quark with pole mass $m_h$, the couplings are related by the decoupling
relation~\cite{Chetyrkin:1997un}
\begin{equation}
\label{decoupling}
\begin{gathered}
a_s^{(N_f)}=a_s\left[1+\delta_1a_s+\delta_2a_s^2+\mathcal{O}(a_s^3)\right],\qquad
a_s\equiv a_s^{(N_f+1)}(\mu),\\
\delta_1=\beta_{0,h}L_h,\qquad
\delta_2=\beta_{0,h}^2L_h^2+\beta_{1,h}L_h+c_h,\qquad
L_h=\ln\frac{\mu^2}{m_h^2},
\end{gathered}
\end{equation}
with
\begin{equation}
\label{decoupling-constants}
\begin{gathered}
\beta_{0,h}=-\frac43T_F=-\frac23,\qquad
\beta_{1,h}=-4T_F\left(\frac53C_A+C_F\right)=-\frac{38}{3},\\
c_h=T_F\left(\frac{32}{9}C_A-15C_F\right)=-\frac{14}{3}.
\end{gathered}
\end{equation}
The gluon PDF changes at the same time~\cite{Buza:1996wv,Bierenbaum:2009zt},
\begin{equation}
\label{gluon-matching}
\Phi_g^{(N_f+1)}=\left[1+a_sA^{(1)}_{gg,h}+a_s^2A^{(2)}_{gg,h}\right]\otimes\Phi_g^{(N_f)}
+a_s^2A^{(2)}_{gq,h}\otimes\Sigma^{(N_f)}+\mathcal{O}(a_s^3),
\end{equation}
where $\Sigma$ is the sum of the light quark and antiquark PDFs, and $1$ stands for
$\delta(1-\xi)$. By momentum
conservation, the lowest-order term equals the coupling coefficient,
\begin{equation}
\label{Agg1}
A^{(1)}_{gg,h}(\xi)=\beta_{0,h}L_h\,\delta(1-\xi),
\end{equation}
since both arise from the heavy-quark loop in the gluon self-energy. 
The OMEs $A_{gg,h}$ and $A_{gq,h}$, together with $A_{hg}$, $A_{hl}$, and the light-quark OMEs, define the
transformation of the PDFs from $N_f$ to $N_f+1$ active flavors. Its inverse is used below to express the
FC terms and the OMEs $A_{hb}$, both defined with $N_f$-flavor PDFs, in terms of $(N_f+1)$-flavor PDFs.

Inserting Eq.~(\ref{decoupling}) and the inverse of Eq.~(\ref{gluon-matching}) into the
FC terms gives the coefficient functions
$\mathcal{H}^{(k)}_{h,b}$ for $(N_f+1)$-flavor coupling and PDFs:
\begin{equation}
\label{Hconv}
\begin{aligned}
\mathcal{H}^{(1)}_{h,g}&=\widehat{F}^{(1)}_{h,g},\qquad
\mathcal{H}^{(2)}_{h,g}=\widehat{F}^{(2)}_{h,g},\qquad
\mathcal{H}^{(2)}_{h,l}=\widehat{F}^{(2)}_{h,l},\\
\mathcal{H}^{(3)}_{h,g}&=\widehat{F}^{(3)}_{h,g}+\beta_{0,h}L_h\,\widehat{F}^{(2)}_{h,g}
+\delta_2\,\widehat{F}^{(1)}_{h,g}-A^{(2)}_{gg,h}\otimes\widehat{F}^{(1)}_{h,g},\\
\mathcal{H}^{(3)}_{h,l}&=\widehat{F}^{(3)}_{h,l}+2\beta_{0,h}L_h\,\widehat{F}^{(2)}_{h,l}
-A^{(2)}_{gq,h}\otimes\widehat{F}^{(1)}_{h,g}.
\end{aligned}
\end{equation}
At $\mathcal{O}(a_s^2)$, the changes in the coupling and in the gluon PDF cancel, because
the product $a_s\Phi_g$ is invariant at this order. At $\mathcal{O}(a_s^3)$, the
cancellation is only partial. The additional terms do not vanish even at $\mu=m_h$,
because of the constant $c_h$ and the nonlogarithmic parts of $A^{(2)}_{gg,h}$ and
$A^{(2)}_{gq,h}$.

The OMEs in the subtraction terms require only the change of the PDFs, which gives
\begin{equation}
\label{Aconv}
\begin{aligned}
\widetilde{A}^{(1)}_{hg}&=A^{(1)}_{hg},\qquad
\widetilde{A}^{(2)}_{hg}=A^{(2)}_{hg}-\beta_{0,h}L_h\,A^{(1)}_{hg},\qquad
\widetilde{A}^{(2)}_{hl}=A^{(2)}_{hl},\\
\widetilde{A}^{(3)}_{hg}&=A^{(3)}_{hg}-\beta_{0,h}L_h\,A^{(2)}_{hg}
+\beta_{0,h}^2L_h^2\,A^{(1)}_{hg}-A^{(2)}_{gg,h}\otimes A^{(1)}_{hg},\\
\widetilde{A}^{(3)}_{hl}&=A^{(3)}_{hl}-A^{(2)}_{gq,h}\otimes A^{(1)}_{hg}.
\end{aligned}
\end{equation}
The coefficient functions of the GMVFN scheme are then given by
Eq.~(\ref{CfromFhat}) in the form
\begin{equation}
\label{Cfinal}
C^{(k)}_{h,b}=\mathcal{H}^{(k)}_{h,b}-\sum_{p=0}^{k-1}
C^{(p)}_{h,h}\otimes\widetilde{A}^{(k-p)}_{hb},\qquad b=g,l,
\end{equation}
where the massless coefficient functions $C^{(p)}_{h,h}$ are evaluated with $N_f+1$
flavors. The flavor-excitation (FE) terms are already defined in this scheme and are not
modified.

It is important to note that a conversion of the coupling alone, yields coefficient functions that must be convoluted with $N_f$-flavor PDFs. This is not appropriate for a calculation with VFN PDFs. If it is combined with VFN PDFs and with the unmodified OMEs, the zero-mass
limit is spoiled\footnote{In this case, the zero-mass limit is not recovered because a term $\beta_{0,h}L_h\,C^{(1)}_{h,g}\otimes\Phi_g$, which grows
logarithmically with $\mu$, remains uncanceled at $\mathcal{O}(a_s^2)$}. In
contrast, Eqs.~(\ref{Hconv})--(\ref{Cfinal}) reproduce the massless coefficient
functions for $Q^2\gg m_h^2$ through $\mathcal{O}(a_s^3)$. In addition, above the bottom-quark threshold the procedure is applied a second time. For the coupling, two successive steps give
\begin{equation}
\label{two-step}
a_s^{(N_f)}=a_s\left\{1+\beta_{0,h}(L_c+L_b)\,a_s
+\left[\beta_{0,h}^2(L_c+L_b)^2+\beta_{1,h}(L_c+L_b)+2c_h\right]a_s^2\right\}
+\mathcal{O}(a_s^4),
\end{equation}
with $a_s\equiv a_s^{(N_f+2)}$, in agreement with the simultaneous decoupling of both
quarks~\cite{Ablinger:2017err}. The genuine two-mass contributions to the OMEs, which
start at $\mathcal{O}(a_s^3)$, are neglected here, as discussed above.

\subsection{Heavy-quark mass definition}
\label{sec:mass-scheme}

The massive coefficient functions and OMEs can be expressed in terms of either the
pole mass $m_h$ or the $\overline{\rm MS}$ mass. For the latter, we use the
scale-invariant value $\overline{m}_h\equiv\overline{m}_h(\overline{m}_h)$. The two
masses are related by~\cite{Chetyrkin:2000yt}
\begin{equation}
\label{mass-relation}
\begin{aligned}
m_h&=\overline{m}_h\left[1+a_s(\mu)\,d_1+a_s^2(\mu)\,d_2+\mathcal{O}(a_s^3)\right],\\
d_1&=\frac{16}{3},\qquad
d_2=K_2+\frac{16}{3}\,\beta_0\ln\frac{\mu^2}{\overline{m}_h^2},\qquad
\beta_0=11-\frac{2}{3}(N_f+1),
\end{aligned}
\end{equation}
where $a_s=a_s^{(N_f+1)}$, $K_2\simeq 215.1-16.7\,N_f$ for $N_f$ massless quarks, and the logarithm in $d_2$
arises from expressing $a_s(\overline{m}_h)$ in terms of $a_s(\mu)$. Let $G^{(k)}(m)$ denote the $\mathcal{O}(a_s^k)$
coefficient of a massive function in the pole-mass scheme, for example
$\mathcal{H}^{(k)}_{h,b}$ or $\widetilde{A}^{(k)}_{hb}$. Since these functions start at
$\mathcal{O}(a_s)$, inserting Eq.~(\ref{mass-relation}) and re-expanding gives the
$\overline{\rm MS}$-mass coefficients
\begin{equation}
\label{mass-conversion}
\begin{aligned}
\overline{G}^{(1)} &= G^{(1)},\\
\overline{G}^{(2)} &= G^{(2)}+d_1\,m\frac{\partial G^{(1)}}{\partial m},\\
\overline{G}^{(3)} &= G^{(3)}+d_1\,m\frac{\partial G^{(2)}}{\partial m}
+d_2\,m\frac{\partial G^{(1)}}{\partial m}
+\frac{d_1^2}{2}\,m^2\frac{\partial^2 G^{(1)}}{\partial m^2},
\end{aligned}
\end{equation}
evaluated at $m=\overline{m}_h$. The conversion must be applied to the flavor-creation and
subtraction terms alike, so that the cancellation of the mass logarithms is
preserved. It is applied to the complete pole-mass expressions of
Sec.~\ref{sec:Nf-matching}, including the logarithms $L_h$ and the constant $c_h=-14/3$.
In the decoupling relation, this is equivalent to replacing $m_h$ by $\overline{m}_h$ and
$c_h$ by $22/9$. The use of the running mass in heavy-quark DIS was introduced in
Ref.~\cite{Alekhin:2010sv}. In the numerical analysis, we set $\mu_R=\mu_F=Q$ and use either the
pole masses $m_c=1.45$~GeV and $m_b=4.75$~GeV, or the $\overline{\rm MS}$ charm mass
$\overline{m}_c(\overline{m}_c)=1.27$~GeV. In each case, the same mass value enters the rescaling
variable $\chi$ defined in Eq.~(\ref{chi}), so that the FE and FC terms
have a common threshold. The two mass definitions are compared in Sec.~\ref{Pheno-results}.

\section{Components $F_{h}$ and $F_{l}$ of inclusive $F(x,Q)$ \label{sec:Fheavy}}

To determine the Wilson coefficient functions, we decompose $F(x,Q)$ according to
the quark flavor that couples to the photon~\cite{Forte:2010ta}. Terms in which the photon
couples to a light ($l$) or heavy ($h$) quark or antiquark are designated as $F_{l}$ and
$F_{h}$, respectively
\begin{equation}
F=\sum_{l=1}^{N_{l}}F_{l}+F_{h},
\end{equation}
with
\begin{equation}
F_{l}(x,Q)=e_{l}^{2}\sum_{a}\left[C_{l,a}\otimes\Phi_{a/p}\right](x,Q)\label{Flight}
\end{equation}
and
\begin{equation}
F_{h}(x,Q)=e_{h}^{2}\sum_{a}\left[C_{h,a}\otimes\Phi_{a/p}\right](x,Q).\label{Fheavy}
\end{equation}
This separation is purely theoretical: $F_{l}$ and $F_{h}$ cannot be measured separately.

The terms $\Delta F_{q/g}$ of Eq.~(\ref{fl11}), in which the two photons couple to different quark lines, do not fit into this
decomposition, and a convention is needed to include them. We classify the quark-initiated terms according to the PDF
with which they are convoluted: those with a light-quark PDF are included in $F_l$, and those with a heavy-quark PDF
in $F_h$. With $f_q\equiv\Phi_{q/p}+\Phi_{\bar q/p}$, they are
\begin{equation}
\label{DeltaFq}
\Delta F_q=a_s^3\,e_q\Big(\sum_{j}e_j\Big)\,c_{11,q}\otimes f_q ,\qquad q=l,h,
\end{equation}
where $j$ runs over the active flavors and $c_{11,q}$ is the massless coefficient function~\cite{Vermaseren:2005qc}
without its charge factor. In the GMVFN calculation, $\Delta F_q$ enters the FE terms through the $\mathcal{O}(a_s^3)$ coefficient function convoluted with the heavy-quark PDF. The corresponding subtraction terms are formally of $\mathcal{O}(a_s^4)$. We performed the calculation with and without them, and we found that the numerical impact is small in both cases. Regarding the $\Delta F_g$ contribution, the associated massive coefficient functions have not yet been computed. Therefore, it cannot be included within FC.

\subsection{The heavy-quark component}

We now focus on $F_h$ and obtain its Wilson coefficients $C_{h,a}$ from the parton-level
functions $F_{h,b}$ in two steps, as described in Sec.~\ref{sec:Theory-framework}. We denote by
\begin{equation}
\label{fh-def}
f_h\equiv\Phi_{h/p}+\Phi_{\bar h/p}
\end{equation}
the sum of the heavy-quark and antiquark PDFs. From here on, the OMEs $A^{(k)}_{hb}$ and
$\widetilde{A}^{(k)}_{hb}$ include both the $h$ and $\bar h$ contributions, so that
$A^{(1)}_{hg}$ is twice the function given in Eq.~(\ref{A1hg}).

For the gluon- and light-quark-initiated channels, the massless collinear poles are removed
first. Equation~(\ref{FibHat}) gives $\widehat{F}^{(1)}_{h,g}=F^{(1)}_{h,g}$ and
$\widehat{F}^{(1)}_{h,l}=0$ at the first order,
\begin{equation}
\label{Fhat2}
\begin{aligned}
\widehat{F}^{(2)}_{h,g}&=F^{(2)}_{h,g}-\widehat{F}^{(1)}_{h,g}\otimes A^{(1)}_{gg},\\
\widehat{F}^{(2)}_{h,l}&=F^{{\rm PS},(2)}_{h,l}-\widehat{F}^{(1)}_{h,g}\otimes A^{(1)}_{gl}
\end{aligned}
\end{equation}
at the second order, and
\begin{equation}
\label{Fhat3}
\begin{aligned}
\widehat{F}^{(3)}_{h,g}&=F^{(3)}_{h,g}-\widehat{F}^{(1)}_{h,g}\otimes A^{(2)}_{gg}
-\widehat{F}^{(2)}_{h,g}\otimes A^{(1)}_{gg}
-\sum_{l}\widehat{F}^{(2)}_{h,l}\otimes A^{(1)}_{lg},\\
\widehat{F}^{(3)}_{h,l}&=F^{{\rm PS},(3)}_{h,l}-\widehat{F}^{(1)}_{h,g}\otimes A^{(2)}_{gl}
-\widehat{F}^{(2)}_{h,g}\otimes A^{(1)}_{gl}
-\widehat{F}^{(2)}_{h,l}\otimes A^{(1)}_{ll}
\end{aligned}
\end{equation}
at the third order, where the sum runs over the light quarks and antiquarks. The functions
$\widehat{F}^{(k)}_{h,b}$ are then converted to $N_f+1$ active flavors, which gives the functions
$\mathcal{H}^{(k)}_{h,b}$ of Eq.~(\ref{Hconv}).

In the second step, the mass logarithms associated with the heavy-quark PDF are subtracted. With
$C^{(0)}_{h,a}(\widehat{x})=\delta_{ha}\,\delta(1-\widehat{x})$, Eq.~(\ref{Cfinal}) gives
\begin{equation}
\label{coefFh1}
\begin{aligned}
C^{(1)}_{h,g}&=\mathcal{H}^{(1)}_{h,g}-C^{(0)}_{h,h}\otimes\widetilde{A}^{(1)}_{hg},\qquad
C^{(1)}_{h,l}=0,\\
C^{(2)}_{h,g}&=\mathcal{H}^{(2)}_{h,g}-C^{(0)}_{h,h}\otimes\widetilde{A}^{(2)}_{hg}
-C^{(1)}_{h,h}\otimes\widetilde{A}^{(1)}_{hg},\\
C^{(2)}_{h,l}&=\mathcal{H}^{(2)}_{h,l}-C^{(0)}_{h,h}\otimes\widetilde{A}^{(2)}_{hl},\\
C^{(3)}_{h,g}&=\mathcal{H}^{(3)}_{h,g}-C^{(0)}_{h,h}\otimes\widetilde{A}^{(3)}_{hg}
-C^{(1)}_{h,h}\otimes\widetilde{A}^{(2)}_{hg}-C^{(2)}_{h,h}\otimes\widetilde{A}^{(1)}_{hg},\\
C^{(3)}_{h,l}&=\mathcal{H}^{(3)}_{h,l}-C^{(0)}_{h,h}\otimes\widetilde{A}^{(3)}_{hl}
-C^{(1)}_{h,h}\otimes\widetilde{A}^{(2)}_{hl}.
\end{aligned}
\end{equation}
The last line does not contain a term with $C^{(2)}_{h,h}$, because $A^{(1)}_{hl}=0$.

The coefficients with a light quark in the initial state involve only flavor-non-diagonal, or
pure-singlet (PS), contributions, defined by
\begin{equation}
G_{i,j}\equiv G_{i,j}^{\rm PS}+\delta_{ij}\,G_{i,j}^{\rm NS},\qquad
G_{i,j}=C_{i,j}^{(k)},\,F_{i,j}^{(k)},\,A_{ij}^{(k)},\qquad k=2,3,
\label{PSNS}
\end{equation}
where NS denotes the non-singlet part. The coefficients $C^{(k)}_{h,h}$ with a heavy quark in the
initial state receive both PS and NS contributions for $k\ge2$, while $C^{(1)}_{h,h}$ is purely
non-singlet.

\subsection{The SACOT-$\chi$ prescription up to ${\cal O}(\alpha_s^3)$ }

In the SACOT scheme, the coefficient functions $C^{(k)}_{h,h}$ of the
FE contributions are replaced by their zero-mass expressions
$c^{(k)}_{h,h}$. In the SACOT-$\chi$ scheme~\cite{Tung:2001mv,Guzzi:2011ew}, these are evaluated with a rescaled momentum fraction,
\begin{equation}
C_{h,h}^{(k)}\left(\frac{x}{\xi},\frac{Q}{\mu},\frac{m_{h}}{Q}\right)\to
c_{h,h}^{(k)}\left(\frac{\chi}{\xi},\frac{Q}{\mu},m_{h}=0\right)\,\theta(\chi\leq\xi\leq1),
\label{ChhChi}
\end{equation}
where
\begin{equation}
\chi=x\,\left(1+\frac{(\sum_{fs} m_h)^{2}}{Q^{2}}\right)\label{chi}
\end{equation}
and $\sum_{fs} m_h$ is the net mass of all heavy particles produced in the final state. The same
replacement is made in the subtraction terms, so that the FE and subtraction contributions have the
same kinematic threshold. For a single heavy-quark pair,
$\chi=x\left(1+4m_h^2/Q^2\right)$. Final states with two heavy-quark pairs appear in the
FE terms starting from $c^{(2)}_{h,h}$, and have a higher threshold.

The heavy-quark PDF is generated by gluon splitting and is formally of $\calO(a_s)$, so that the
term $a_s^{k}\,c^{(k)}_{h,h}\otimes f_h$ contributes at $\calO(a_s^{k+1})$. At $\calO(\alpha_s)$,
the heavy-quark component is
\begin{equation}\label{eq:ACOT1}
a_s F_{h}^{(1)}=e_h^2\left\{a_s\left(\mathcal{H}^{(1)}_{h,g}
-c_{h,h}^{(0)}\otimes \widetilde{A}_{hg}^{(1)}\right)\otimes g
+c_{h,h}^{(0)}\otimes f_{h}\right\},
\end{equation}
where $g\equiv\Phi_{g/p}$ is the gluon PDF. At $\calO(\alpha_s^2)$, the light-quark-initiated
(pure-singlet (PS)) channel also contributes~\cite{Guzzi:2011ew},
\begin{equation}
\label{eq:ACOT2}
\begin{aligned}
a_s^2 F^{(2)}_{h}=e_h^2\Big\{
&a_s^2\left(\mathcal{H}_{h,g}^{(2)}-c_{h,h}^{(0)}\otimes \widetilde{A}_{hg}^{(2)}
-c_{h,h}^{(1)}\otimes \widetilde{A}_{hg}^{(1)}\right)\otimes g\\
+&a_s^2\left(\mathcal{H}_{h,l}^{(2)}-c_{h,h}^{(0)}\otimes \widetilde{A}_{hl}^{(2)}\right)\otimes\Sigma
+a_s\,c_{h,h}^{(1)}\otimes f_h\Big\},
\end{aligned}
\end{equation}
and at $\calO(\alpha_s^3)$ we have
\begin{equation}
\label{eq:ACOT-eps}
\begin{aligned}
a_s^3 F^{(3)}_{h}=e_h^2\Big\{
&a_s^3\left(\mathcal{H}_{h,g}^{(3)}-c_{h,h}^{(0)}\otimes \widetilde{A}_{hg}^{(3)}
-c_{h,h}^{(1)}\otimes \widetilde{A}_{hg}^{(2)}
-c_{h,h}^{(2)}\otimes \widetilde{A}_{hg}^{(1)}\right)\otimes g\\
+&a_s^3\left(\mathcal{H}_{h,l}^{(3)}-c_{h,h}^{(0)}\otimes \widetilde{A}_{hl}^{(3)}
-c_{h,h}^{(1)}\otimes \widetilde{A}_{hl}^{(2)}\right)\otimes\Sigma
+a_s^2\,c_{h,h}^{(2)}\otimes f_h\Big\},
\end{aligned}
\end{equation}
where
\begin{equation}
c_{h,h}^{(1)}=c_{h,h}^{{\rm NS},(1)},\qquad
c_{h,h}^{(2)}=c_{h,h}^{{\rm NS},(2)}+c_{h,h}^{{\rm PS},(2)}.
\end{equation}
The coupling, the PDFs, and the massless coefficient functions in
Eqs.~(\ref{eq:ACOT1})--(\ref{eq:ACOT-eps}) are defined with $N_f+1$ active flavors.

The FE terms can be extended by one order to improve the zero-mass limit at $Q^2\gg m_h^2$, where
the logarithms contained in $f_h$ compensate the additional power of $a_s$. In
Ref.~\cite{Guzzi:2011ew}, the term $a_s^2\,c^{{\rm NS},(2)}_{h,h}\otimes f_h$, which is formally 
$\calO(a_s^3)$, was added in this way to Eq.~(\ref{eq:ACOT2}). In the next order, the corresponding term is $a_s^3\,c^{(3)}_{h,h}\otimes f_h$, which is formally $\calO(a_s^4)$. We included this contribution and verified that its numerical impact is minuscule.

\subsection{Light-quark component $F_l$ up to $\mathcal{O}(\alpha_s^3)$}
\label{sec:Flight}

In the light-quark component $F_l$, the photon couples to a light quark, and heavy quarks enter only
through gluon splittings, virtual loops, and the heavy-quark PDF. We extend the
$\mathcal{O}(\alpha_s^2)$ treatment of Ref.~\cite{Guzzi:2011ew} to $\mathcal{O}(\alpha_s^3)$. As in
Sec.~\ref{sec:Nf-matching}, $N_f$ is the number of light flavors, while the coupling and the PDFs are defined with
$N_f+1$ active flavors. With $f_l\equiv\Phi_{l/p}+\Phi_{\bar l/p}$ and $\Sigma=\sum_{l}f_l$,
Eq.~(\ref{Flight}) becomes
\begin{equation}
\label{Fl-decomp}
\frac{F_l}{e_l^2}=C^{\rm NS}_{l,l}\otimes f_l+C^{\rm PS}_{l,l}\otimes\Sigma
+C_{l,g}\otimes g+C_{l,h}\otimes f_h .
\end{equation}
We denote by $c^{(k)}_{l,b}$ the massless coefficient functions~\cite{Moch:2004xu,Vermaseren:2005qc}, normalized to a single light
flavor. Their dependence on the number of flavors is shown as an argument when it matters.

{\bf Orders $\alpha_s^0$ to $\alpha_s^2$.} Through $\mathcal{O}(\alpha_s)$, $F_l$ does not depend on the heavy-quark mass, and
$C^{{\rm NS},(0)}_{l,l}=c^{(0)}_{l,l}$, $C^{{\rm NS},(1)}_{l,l}=c^{(1)}_{l,l}$, and
$C^{(1)}_{l,g}=c^{(1)}_{l,g}$. At $\mathcal{O}(a_s^2)$, a heavy-quark pair can be attached to the light-quark line through a virtual
gluon. This contribution is non-singlet, and gives
\begin{equation}
\label{Cl2}
\begin{aligned}
C^{{\rm NS},(2)}_{l,l}&=c^{{\rm NS},(2)}_{l,l}(N_f)+\widehat{F}^{{\rm NS},(2)}_{l,l;h}
+\beta_{0,h}L_h\,c^{(1)}_{l,l}-c^{(0)}_{l,l}\otimes A^{{\rm NS},(2)}_{ll,h},\\
C^{{\rm PS},(2)}_{l,l}&=C^{(2)}_{l,h}=c^{{\rm PS},(2)},\qquad
C^{(2)}_{l,g}=c^{(2)}_{l,g}.
\end{aligned}
\end{equation}
As for $F_h$, these relations can be written in terms of the functions $\mathcal{H}^{(k)}_{l,b}$, which are obtained
by expressing the coupling and the gluon PDF in the $(N_f+1)$-flavor scheme, as in Eq.~(\ref{Hconv}):
\begin{equation}
\label{Cl2-H}
\begin{aligned}
C^{{\rm NS},(2)}_{l,l}&=\mathcal{H}^{{\rm NS},(2)}_{l,l}-c^{(0)}_{l,l}\otimes A^{{\rm NS},(2)}_{ll,h},\qquad
C^{{\rm PS},(2)}_{l,l}=\mathcal{H}^{{\rm PS},(2)}_{l,l},\qquad
C^{(2)}_{l,g}=\mathcal{H}^{(2)}_{l,g},\\
\mathcal{H}^{{\rm NS},(2)}_{l,l}&=c^{{\rm NS},(2)}_{l,l}(N_f)+\widehat{F}^{{\rm NS},(2)}_{l,l;h}
+\beta_{0,h}L_h\,c^{(1)}_{l,l},\qquad
\mathcal{H}^{{\rm PS},(2)}_{l,l}=c^{{\rm PS},(2)},\qquad
\mathcal{H}^{(2)}_{l,g}=c^{(2)}_{l,g}.
\end{aligned}
\end{equation}
The change of the light-quark PDFs, which does not affect $F_h$ at the order considered, is not included in
$\mathcal{H}^{(k)}_{l,b}$ and appears as an explicit subtraction with $A_{ll,h}$.

Here $\widehat{F}^{{\rm NS},(2)}_{l,l;h}$ is the heavy-quark contribution computed with full mass dependence and
with $a_s^{(N_f)}$
\begin{equation}
\label{FlNS2}
\widehat{F}^{{\rm NS},(2)}_{l,l;h}\left(x,\frac{Q^2}{m_h^2}\right)
=\left[L^{{\rm NS},(2)}_{2,q}\left(x,\frac{Q^2}{m_h^2}\right)\right]_+,\qquad
\int_0^1dx\,\widehat{F}^{{\rm NS},(2)}_{l,l;h}=0,
\end{equation}
where $L^{{\rm NS},(2)}_{I,q}$, with $I=2,L$, describes the emission of a real heavy-quark pair~\cite{Buza:1995ie}, and the virtual
contribution is fixed by the Adler sum rule~\cite{Guzzi:2011ew}. For $F_L$, there is no virtual contribution at this order, and
$\widehat{F}^{{\rm NS},(2)}_{l,l;h}=L^{{\rm NS},(2)}_{L,q}$. The term $\beta_{0,h}L_h\,c^{(1)}_{l,l}$ arises from the decoupling relation in
Eq.~(\ref{decoupling}), and the OME $A^{{\rm NS},(2)}_{ll,h}$~\cite{Buza:1996wv} from the change of the light-quark PDF at the heavy-quark
threshold. The latter does not contribute to $F_L$, because $c^{(0)}_{l,l}=0$. At $Q^2\gg m_h^2$,
\begin{equation}
\label{FlNS2-asy}
\widehat{F}^{{\rm NS},(2)}_{l,l;h}\to A^{{\rm NS},(2)}_{ll,h}\otimes c^{(0)}_{l,l}-\beta_{0,h}L_h\,c^{(1)}_{l,l}
+c^{{\rm NS},(2)}_{l,l}(N_f+1)-c^{{\rm NS},(2)}_{l,l}(N_f),
\end{equation}
or, equivalently,
\begin{equation}
\label{FlNS2-asy-H}
\mathcal{H}^{{\rm NS},(2)}_{l,l}\to c^{{\rm NS},(2)}_{l,l}(N_f+1)
+c^{(0)}_{l,l}\otimes A^{{\rm NS},(2)}_{ll,h},
\end{equation}
so that all mass logarithms cancel in Eqs.~(\ref{Cl2}) and (\ref{Cl2-H}), and $C^{{\rm NS},(2)}_{l,l}\to c^{{\rm NS},(2)}_{l,l}(N_f+1)$. In the gluon
channel, the changes in the coupling and in the gluon PDF cancel at this order, as in Eq.~(\ref{Hconv}), and no
heavy-quark contribution remains. The real emission of a heavy-quark pair requires $\xi\geq\chi$, with $\chi=x(1+4m_h^2/Q^2)$. Following
Ref.~\cite{Guzzi:2011ew}, $A^{{\rm NS},(2)}_{ll,h}$ is evaluated at $\chi/\xi$, so that it has the same threshold.

Collecting all channels, the $\mathcal{O}(\alpha_s^2)$ contribution to the light-quark component is
\begin{equation}
\label{Fl2}
a_s^2F^{(2)}_l=e_l^2\,a_s^2\left\{
\left(\mathcal{H}^{{\rm NS},(2)}_{l,l}-c^{(0)}_{l,l}\otimes A^{{\rm NS},(2)}_{ll,h}\right)\otimes f_l
+\mathcal{H}^{{\rm PS},(2)}_{l,l}\otimes\left(\Sigma+f_h\right)
+\mathcal{H}^{(2)}_{l,g}\otimes g\right\},
\end{equation}
where the combination in parentheses in the first term is $C^{{\rm NS},(2)}_{l,l}$. This is the equivalent of Eq.~(39) of
Ref.~\cite{Guzzi:2011ew}, where the singlet PDF, defined in Eq.~(25) of that reference, is summed over the light quarks
and the heavy quark, and therefore corresponds to $\Sigma+f_h$ in our notation. The term with $f_h$ is formally of
$\mathcal{O}(a_s^3)$.

{\bf Order $\alpha_s^3$.} At this order, heavy quarks contribute to all channels. Let $\widehat{F}^{(3)}_{l,b;h}$, with $b=l$ (NS), $l'\neq l$ (PS), or $g$, denote the heavy-quark contributions to the partonic light-quark structure functions, computed with full mass dependence, $N_f$-flavor coupling and PDFs, and
with the massless collinear poles removed as in Eq.~(\ref{FibHat}). Inserting Eqs.~(\ref{decoupling}) and (\ref{gluon-matching}) and the
matching relation of the light-quark PDFs, and subtracting the logarithm associated with the heavy-quark PDF, we find
\begin{equation}
\label{Cl3}
\begin{aligned}
C^{{\rm NS},(3)}_{l,l}&=c^{{\rm NS},(3)}_{l,l}(N_f)+\widehat{F}^{{\rm NS},(3)}_{l,l;h}
+2\beta_{0,h}L_h\left[c^{{\rm NS},(2)}_{l,l}(N_f)+\widehat{F}^{{\rm NS},(2)}_{l,l;h}\right]
+\delta_2\,c^{(1)}_{l,l}\\
&\quad-c^{(0)}_{l,l}\otimes A^{{\rm NS},(3)}_{ll,h}-c^{(1)}_{l,l}\otimes A^{{\rm NS},(2)}_{ll,h},\\
C^{{\rm PS},(3)}_{l,l}&=c^{{\rm PS},(3)}(N_f)+\widehat{F}^{{\rm PS},(3)}_{l,l;h}+2\beta_{0,h}L_h\,c^{{\rm PS},(2)}
-c^{(0)}_{l,l}\otimes A^{{\rm PS},(3)}_{ll,h}-c^{(1)}_{l,g}\otimes A^{(2)}_{gq,h},\\
C^{(3)}_{l,g}&=c^{(3)}_{l,g}(N_f)+\widehat{F}^{(3)}_{l,g;h}+\beta_{0,h}L_h\,c^{(2)}_{l,g}+\delta_2\,c^{(1)}_{l,g}\\
&\quad-c^{(0)}_{l,l}\otimes A^{(3)}_{lg,h}-c^{(1)}_{l,g}\otimes A^{(2)}_{gg,h}
-c^{{\rm PS},(2)}\otimes\widetilde{A}^{(1)}_{hg},
\end{aligned}
\end{equation}
where coefficient $\delta_2$ is in Eq.~(\ref{decoupling}). In terms of the functions, we obtain $\mathcal{H}^{(3)}_{l,b}$,
\begin{equation}
\label{Cl3-H}
\begin{aligned}
C^{{\rm NS},(3)}_{l,l}&=\mathcal{H}^{{\rm NS},(3)}_{l,l}
-c^{(0)}_{l,l}\otimes A^{{\rm NS},(3)}_{ll,h}-c^{(1)}_{l,l}\otimes A^{{\rm NS},(2)}_{ll,h},\\
C^{{\rm PS},(3)}_{l,l}&=\mathcal{H}^{{\rm PS},(3)}_{l,l}-c^{(0)}_{l,l}\otimes A^{{\rm PS},(3)}_{ll,h},\\
C^{(3)}_{l,g}&=\mathcal{H}^{(3)}_{l,g}-c^{(0)}_{l,l}\otimes A^{(3)}_{lg,h}
-c^{{\rm PS},(2)}\otimes\widetilde{A}^{(1)}_{hg},
\end{aligned}
\end{equation}
with
\begin{equation}
\label{Hl3}
\begin{aligned}
\mathcal{H}^{{\rm NS},(3)}_{l,l}&=c^{{\rm NS},(3)}_{l,l}(N_f)+\widehat{F}^{{\rm NS},(3)}_{l,l;h}
+2\beta_{0,h}L_h\left[c^{{\rm NS},(2)}_{l,l}(N_f)+\widehat{F}^{{\rm NS},(2)}_{l,l;h}\right]
+\delta_2\,c^{(1)}_{l,l},\\
\mathcal{H}^{{\rm PS},(3)}_{l,l}&=c^{{\rm PS},(3)}(N_f)+\widehat{F}^{{\rm PS},(3)}_{l,l;h}
+2\beta_{0,h}L_h\,c^{{\rm PS},(2)}-A^{(2)}_{gq,h}\otimes c^{(1)}_{l,g},\\
\mathcal{H}^{(3)}_{l,g}&=c^{(3)}_{l,g}(N_f)+\widehat{F}^{(3)}_{l,g;h}+\beta_{0,h}L_h\,c^{(2)}_{l,g}
+\delta_2\,c^{(1)}_{l,g}-A^{(2)}_{gg,h}\otimes c^{(1)}_{l,g}.
\end{aligned}
\end{equation}
The last two functions have the same form as $\mathcal{H}^{(3)}_{h,l}$ and $\mathcal{H}^{(3)}_{h,g}$ in
Eq.~(\ref{Hconv}). The OMEs $A^{{\rm NS},(3)}_{ll,h}$~\cite{Ablinger:2014vwa},
$A^{{\rm PS},(3)}_{ll,h}$, and $A^{(3)}_{lg,h}$~\cite{Ablinger:2010ty} include both the $l$ and $\bar l$ contributions of a single light flavor.
The last term in $C^{(3)}_{l,g}$ is the subtraction for the flavor-excitation contribution
$a_s^2\,c^{{\rm PS},(2)}\otimes f_h$ of Eq.~(\ref{Fl2}) which is formally of $\mathcal{O}(a_s^3)$.

For $Q^2\gg m_h^2$, the massive calculation factorizes: the functions $c^{(3)}_{l,b}(N_f)+\widehat{F}^{(3)}_{l,b;h}$
reduce to the massless coefficient functions with $N_f+1$ flavors convoluted with the OMEs that relate the two schemes~\cite{Behring:2014eya,Ablinger:2025awb}. The subtraction terms in Eq.~(\ref{Cl3}) remove exactly these OME contributions, so that all mass logarithms cancel and
\begin{equation}
\label{Cl3-ZM}
C^{{\rm NS},(3)}_{l,l}\to c^{{\rm NS},(3)}_{l,l}(N_f+1),\qquad
C^{{\rm PS},(3)}_{l,l}\to c^{{\rm PS},(3)}(N_f+1),\qquad
C^{(3)}_{l,g}\to c^{(3)}_{l,g}(N_f+1).
\end{equation}
For arbitrary $Q^2/m_h^2$, the functions $\widehat{F}^{(3)}_{l,b;h}$ are not known. 
We therefore use Eq.~(\ref{Cl3-ZM}) at all $Q$ above the heavy-quark threshold, 
while mass dependence is retained at $\mathcal{O}(a_s^3)$ by using the approximations studied in Ref.~\cite{Barontini:2026drp}.

In terms of the functions $\mathcal{H}^{(3)}_{l,b}$, the $\mathcal{O}(\alpha_s^3)$ contribution to $F_l$ is
\begin{equation}
\label{Fl3}
\begin{aligned}
a_s^3F^{(3)}_l=e_l^2\,a_s^3\Big\{
&\left(\mathcal{H}^{{\rm NS},(3)}_{l,l}-c^{(0)}_{l,l}\otimes A^{{\rm NS},(3)}_{ll,h}
-c^{(1)}_{l,l}\otimes A^{{\rm NS},(2)}_{ll,h}\right)\otimes f_l\\
+&\left(\mathcal{H}^{{\rm PS},(3)}_{l,l}-c^{(0)}_{l,l}\otimes A^{{\rm PS},(3)}_{ll,h}\right)\otimes\Sigma\\
+&\left(\mathcal{H}^{(3)}_{l,g}-c^{(0)}_{l,l}\otimes A^{(3)}_{lg,h}
-c^{{\rm PS},(2)}\otimes\widetilde{A}^{(1)}_{hg}\right)\otimes g\Big\},
\end{aligned}
\end{equation}
where the FE term $a_s^2\,c^{{\rm PS},(2)}\otimes f_h$ is not repeated, because it is already included in
Eq.~(\ref{Fl2}). If Eq.~(\ref{Fl2}) retains only terms up to $\mathcal{O}(\alpha_s^2)$, this FE term must be added to
Eq.~(\ref{Fl3}).

The light-quark OMEs $A_{ll,h}$ and $A_{lg,h}$ appear without a tilde, because the conversion to
$(N_f+1)$-flavor PDFs modifies them only at $\mathcal{O}(a_s^4)$. When the limit in Eq.~(\ref{Cl3-ZM}) is taken, the OMEs
cancel against the mass logarithms of $\mathcal{H}^{(3)}_{l,b}$, and each combination in parentheses reduces to the
massless coefficient function with $N_f+1$ flavors. The OMEs therefore do not appear explicitly in the
$\mathcal{O}(a_s^3)$ terms of the light-quark component at N$^3$LO, which is given by
\begin{equation}
\label{Fl-N3LO}
\begin{aligned}
\frac{F_l}{e_l^2}\bigg|_{\rm N^3LO}&=
\left[c^{(0)}_{l,l}+a_s\,c^{(1)}_{l,l}+a_s^2\,C^{{\rm NS},(2)}_{l,l}+a_s^3\,c^{{\rm NS},(3)}_{l,l}\right]\otimes f_l\\
&+\left[a_s^2\,c^{{\rm PS},(2)}+a_s^3\,c^{{\rm PS},(3)}\right]\otimes\left(\Sigma+f_h\right)
+\left[a_s\,c^{(1)}_{l,g}+a_s^2\,c^{(2)}_{l,g}+a_s^3\,c^{(3)}_{l,g}\right]\otimes g ,
\end{aligned}
\end{equation}
where the massless functions of $\mathcal{O}(a_s^3)$ are evaluated with $N_f+1$ flavors. The term
$a_s^3\,c^{{\rm PS},(3)}\otimes f_h$ is formally of $\mathcal{O}(a_s^4)$. It is included to recover the complete N$^3$LO zero-mass result at
$Q^2\gg m_h^2$, in analogy with the term $a_s^3\,c^{(3)}_{h,h}\otimes f_h$ in $F_h$. 
Among the coefficient functions in Eq.~(\ref{Fl-N3LO}), the heavy-quark mass enters only through
$C^{{\rm NS},(2)}_{l,l}$ and through the rescaling variable $\chi$ in the FE term $a_s^2\,c^{{\rm PS},(2)}\otimes f_h$ and in its subtraction, which are evaluated according to Eq.~(\ref{ChhChi}).
Elsewhere, $m_h$ enters $F_l$ only through the heavy-quark PDF and the coupling.

\section{Subtraction and Residual PDFs}
\label{sec:residual-PDFs}

The FE and subtraction terms of Sec.~\ref{sec:Fheavy} cancel to a large extent near the heavy-quark threshold up to non unique power-like corrections $(m_h^2/Q^2)^p$ with $p>0$. This cancellation as well as its numerical implementation are facilitated if FE and subtraction terms are combined at the level of the PDFs. To this end, we
use the subtraction and residual heavy-quark PDFs introduced in Ref.~\cite{Guzzi:2024can} for
proton--proton collisions, and extend them to $\mathcal{O}(\alpha_s^3)$ in DIS.

As in Sec.~\ref{sec:Fheavy}, $f_h$ is the sum of the heavy-quark and antiquark PDFs, $g$ and
$\Sigma$ are the gluon and light-quark singlet PDFs, and the OMEs include both the $h$ and
$\bar h$ contributions. The coupling and all PDFs are defined with $N_f+1$ active flavors.

When the evolution of $f_h$ is expanded in $a_s$ at fixed order, the heavy-quark PDF is generated
perturbatively from the light partons. The term of order $a_s^k$ defines the subtraction PDF,
\begin{equation}
\label{subPDF}
\widetilde{f}^{(k)}_h(x,\mu)\equiv a_s^k\left[\widetilde{A}^{(k)}_{hg}\otimes g
+\widetilde{A}^{(k)}_{hl}\otimes\Sigma\right](x,\mu),\qquad
\widetilde{f}^{(\le k)}_h\equiv\sum_{j=1}^{k}\widetilde{f}^{(j)}_h,
\end{equation}
with $\widetilde{A}^{(1)}_{hl}=0$. The residual PDF is the part of $f_h$ that is not reproduced by
this expansion,
\begin{equation}
\label{resPDF}
\delta f^{(\le k)}_h\equiv f_h-\widetilde{f}^{(\le k)}_h .
\end{equation}
Both are universal, that is, they depend on the OMEs and on the proton PDFs, but not on the hard process.
They can therefore be computed once and tabulated together with the PDFs.

\subsection{The $F_h$ and $F_l$ structure function components in terms of residual PDFs}

The heavy-quark PDF starts at $\mathcal{O}(a_s)$, so that the FE term
$a_s^p\,c^{(p)}_{h,h}\otimes f_h$ contributes from $\mathcal{O}(a_s^{p+1})$. Adding
Eqs.~(\ref{eq:ACOT1})--(\ref{eq:ACOT-eps}) and collecting the terms multiplied by the same
massless coefficient function $c^{(p)}_{h,h}$, we find through $\mathcal{O}(a_s^n)$
\begin{equation}
\label{master-residual}
\frac{F_h}{e_h^2}\bigg|_{\mathcal{O}(a_s^n)}=
\sum_{k=1}^{n}a_s^k\left[\mathcal{H}^{(k)}_{h,g}\otimes g
+\mathcal{H}^{(k)}_{h,l}\otimes\Sigma\right]
+\sum_{p=0}^{n-1}a_s^p\,c^{(p)}_{h,h}\otimes\delta f^{(\le n-p)}_h ,
\end{equation}
with $\mathcal{H}^{(1)}_{h,l}=0$. The first sum contains the flavor-creation (FC) terms, and the
second combines the FE and subtraction terms. The order of the residual PDF decreases as the order
of the coefficient function increases, so that each product is subtracted up to the same total
power of $a_s$. Explicitly, at NLO,
\begin{equation}
\label{FhNLO}
\frac{F_h}{e_h^2}\bigg|_{\rm NLO}=a_s\,\mathcal{H}^{(1)}_{h,g}\otimes g
+c^{(0)}_{h,h}\otimes\delta f^{(1)}_h ,
\end{equation}
at NNLO,
\begin{equation}
\label{n2lo-residual}
\begin{aligned}
\frac{F_h}{e_h^2}\bigg|_{\rm NNLO}&=
\left(a_s\mathcal{H}^{(1)}_{h,g}+a_s^2\mathcal{H}^{(2)}_{h,g}\right)\otimes g
+a_s^2\mathcal{H}^{(2)}_{h,l}\otimes\Sigma\\
&+c^{(0)}_{h,h}\otimes\delta f^{(\le2)}_h+a_s\,c^{(1)}_{h,h}\otimes\delta f^{(1)}_h ,
\end{aligned}
\end{equation}
and at N$^3$LO,
\begin{equation}
\label{n3lo-LMO}
\begin{aligned}
\frac{F_h}{e_h^2}\bigg|_{\rm N^3LO}&=
\left(a_s\mathcal{H}^{(1)}_{h,g}+a_s^2\mathcal{H}^{(2)}_{h,g}
+a_s^3\mathcal{H}^{(3)}_{h,g}\right)\otimes g
+\left(a_s^2\mathcal{H}^{(2)}_{h,l}+a_s^3\mathcal{H}^{(3)}_{h,l}\right)\otimes\Sigma\\
&+c^{(0)}_{h,h}\otimes\delta f^{(\le3)}_h
+a_s\,c^{(1)}_{h,h}\otimes\delta f^{(\le2)}_h
+a_s^2\,c^{(2)}_{h,h}\otimes\delta f^{(1)}_h ,
\end{aligned}
\end{equation}
where $\delta f^{(1)}_h\equiv\delta f^{(\le1)}_h$. The residual PDFs are consistently evolved at the order of the corresponding structure function. 
That is, the NNLO evolution is used for both the PDFs and residuals in Eq.~(\ref{n2lo-residual}) and the N$^3$LO evolution in Eq.~(\ref{n3lo-LMO}).

For $F_L$, the coefficient $c^{(0)}_{h,h}$ vanishes, and only
$\delta f^{(1)}_h$ and $\delta f^{(\le2)}_h$ are needed at N$^3$LO.

According to the SACOT-$\chi$ prescription in Eq.~(\ref{ChhChi}), the massless coefficient functions
in the second sum of Eq.~(\ref{master-residual}) are convoluted with the residual PDFs over the range
$\chi\le\xi\le1$. 

The light-quark component can also be written in terms of the residual PDFs. Inserting
$f_h=\delta f^{(1)}_h+a_s\widetilde{A}^{(1)}_{hg}\otimes g$ in the term
$a_s^2\,c^{{\rm PS},(2)}\otimes f_h$ of Eq.~(\ref{Fl-N3LO}), we obtain

\begin{equation}
\label{Fl-N3LO-residual}
\begin{aligned}
\frac{F_l}{e_l^2}\bigg|_{\rm N^3LO}&=
\left[c^{(0)}_{l,l}+a_s\,c^{(1)}_{l,l}+a_s^2\,C^{{\rm NS},(2)}_{l,l}
+a_s^3\,c^{{\rm NS},(3)}_{l,l}\right]\otimes f_l
+\left[a_s^2\,c^{{\rm PS},(2)}+a_s^3\,c^{{\rm PS},(3)}\right]\otimes\Sigma\\
&+\left[a_s\,c^{(1)}_{l,g}+a_s^2\,c^{(2)}_{l,g}
+a_s^3\left(c^{(3)}_{l,g}+c^{{\rm PS},(2)}\otimes\widetilde{A}^{(1)}_{hg}\right)\right]\otimes g\\
&+a_s^2\,c^{{\rm PS},(2)}\otimes\delta f^{(1)}_h
+a_s^3\,c^{{\rm PS},(3)}\otimes f_h .
\end{aligned}
\end{equation}
 This expression is identical to Eq.~(\ref{Fl-N3LO}). 
The massless functions of $\mathcal{O}(a_s^3)$ are
evaluated with $N_f+1$ flavors. The last term is not accompanied by a subtraction, which would be of
$\mathcal{O}(a_s^4)$.

\begin{figure}
\centering
\includegraphics[width=0.49\linewidth]{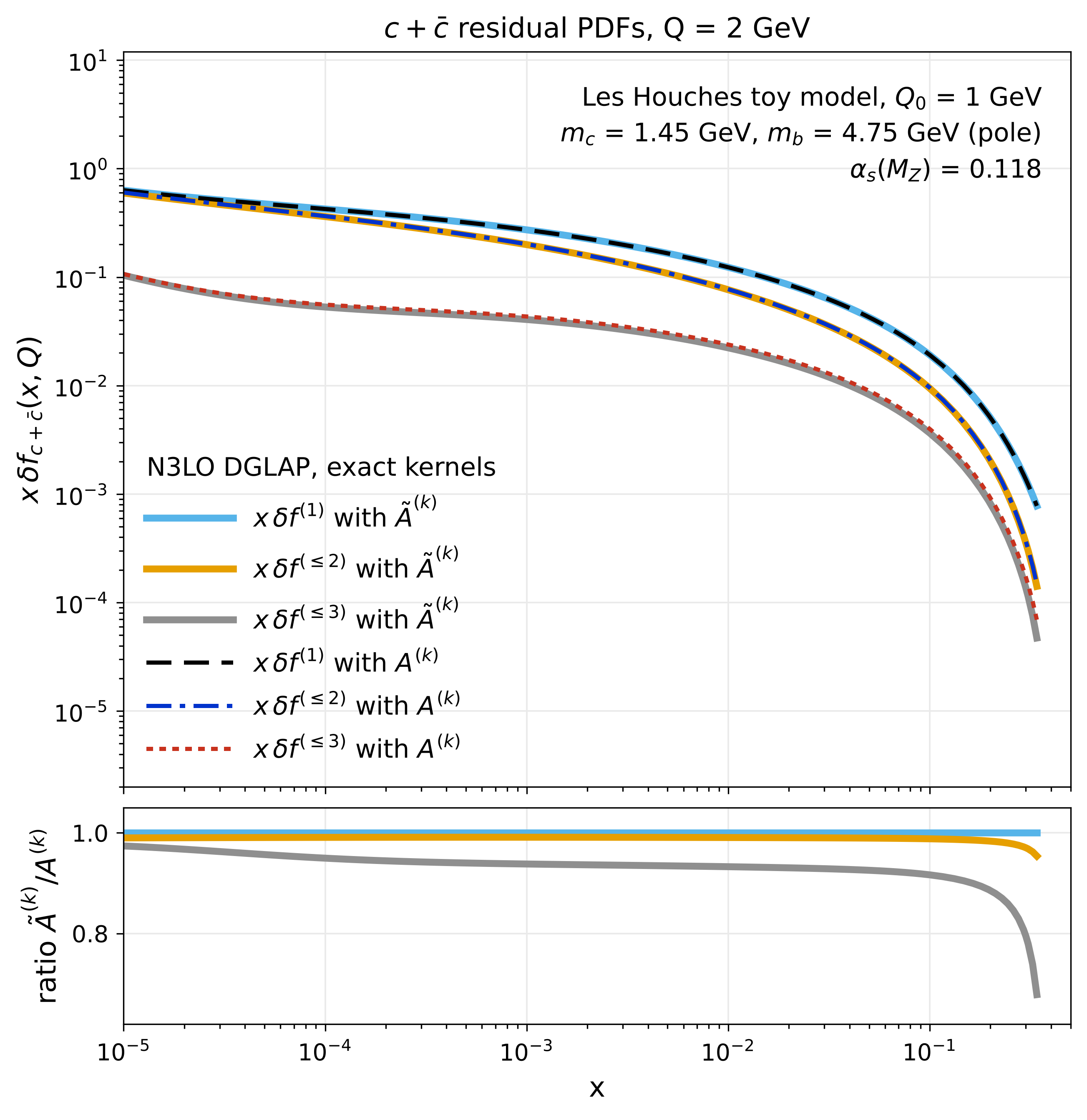}
\includegraphics[width=0.49\linewidth]{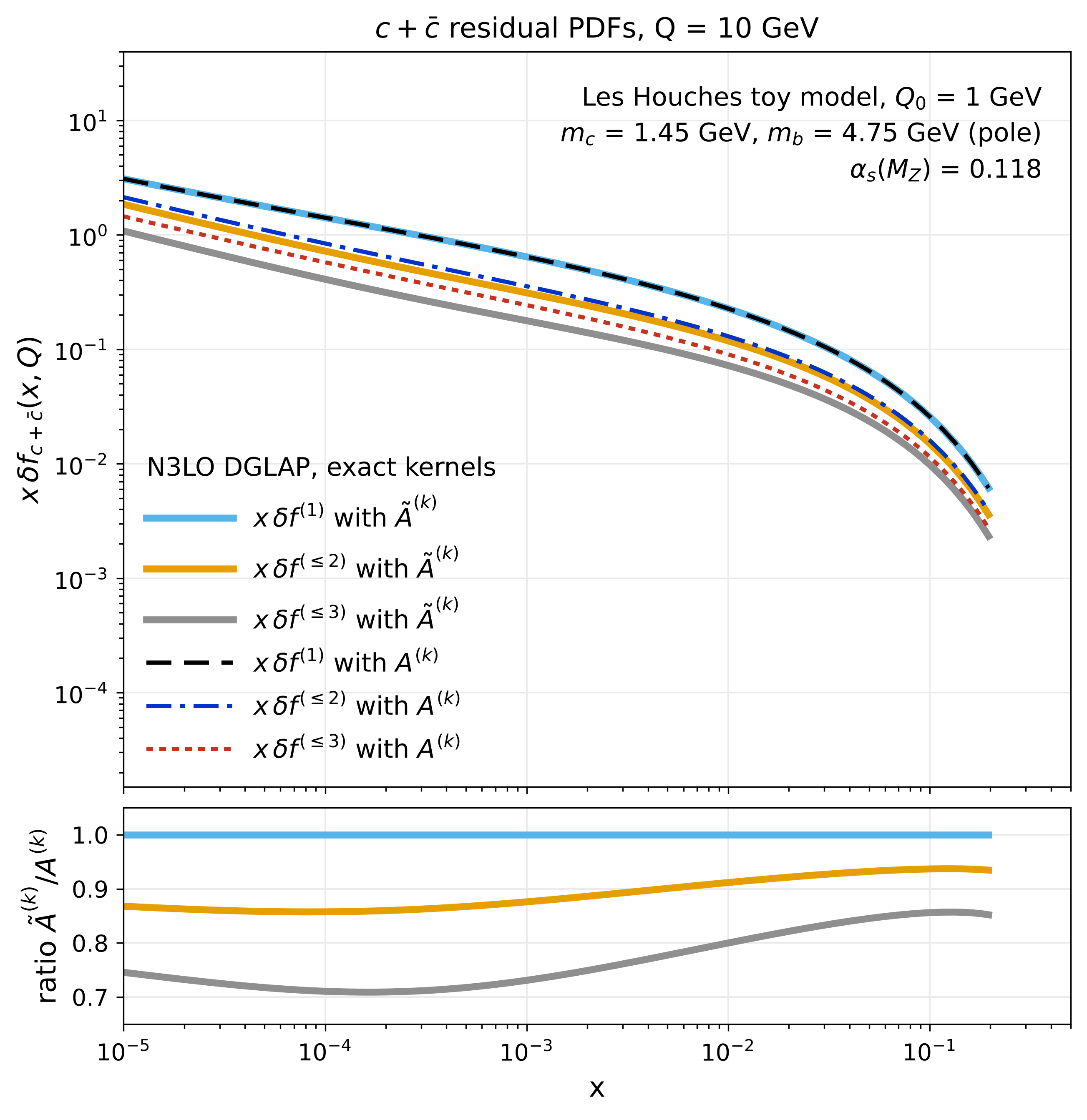}
\caption{Residual $c+\bar c$ PDFs at $Q=2$~GeV (left) and $Q=10$~GeV (right), with $\mu_R=\mu_F=Q$,
obtained with \textsc{Candia-v2} and the exact N$^3$LO kernels. The Les Houches toy model input is used:
$Q_0=1$~GeV, $m_c=1.45$~GeV, $m_b=4.75$~GeV (pole masses), and $\alpha_s(M_Z)=0.118$. Solid lines are
obtained with the converted OMEs $\widetilde{A}^{(k)}_{hb}$ of Eq.~(\ref{Aconv}), broken lines with the
original $A^{(k)}_{hb}$. The lower panels show the ratio of the two.}
\label{fig-residuals-pole}
\end{figure}

In Figure~\ref{fig-residuals-pole} we show the residual $c+\bar c$ PDFs at $Q=2$ and 10~GeV, obtained with \texttt{Candia-v2} using the exact N$^3$LO evolution kernels. For this illustration, we use the Les
Houches toy parametrization of the input PDFs~\cite{Giele:2002hx,Dittmar:2005ed} at $Q_0=1$~GeV, with
$\alpha_s(M_Z)=0.118$ and the pole masses $m_c=1.45$~GeV and $m_b=4.75$~GeV. A clear convergence pattern is observed: for both values of $Q$, the residual decreases with each additional order over
the whole $x$ range shown. At $Q=10$~GeV, the reduction is similar at the second and third orders. At
$Q=2$~GeV, most of the reduction at small $x$ comes from the third order, which illustrates the importance of the three-loop OMEs near threshold.

The figure also compares the residuals computed with the converted OMEs $\widetilde{A}^{(k)}_{hb}$ of
Eq.~(\ref{Aconv}), as required by Eq.~(\ref{subPDF}), with those obtained from the original $A^{(k)}_{hb}$. The first-order residuals coincide, because $\widetilde{A}^{(1)}_{hg}=A^{(1)}_{hg}$. At higher orders, the residuals computed with $\widetilde{A}^{(k)}_{hb}$ are smaller. The conversion of the OMEs to $N_f+1$ active flavors is not negligible at higher orders, and it improves the convergence of the residual PDFs.

\subsection{Limits and simplified expression for $F_h$}

Equation~(\ref{master-residual}) displays the two limits of the GMVFN scheme. For $Q$ close to
$m_h$, the logarithms $\ln(\mu^2/m_h^2)$ are small and the fixed-order expansion of $f_h$ is
reliable. The residual $\delta f^{(\le k)}_h$ is then of $\mathcal{O}(a_s^{k+1})$, and $F_h$ reduces
to the FC terms, that is, to the FFN result up to higher orders. For $Q^2\gg m_h^2$, the residual
contains the logarithms resummed by the evolution equations beyond the fixed order, which are absent
in the FC terms, and $F_h$ approaches the zero-mass result.

Equation~(\ref{n3lo-LMO}) is the lowest mandatory order (LMO) expression~\cite{Guzzi:2024can} at
$\mathcal{O}(\alpha_s^3)$: it contains all terms up to this order that must be present in any
realization of the ACOT scheme. It is our default choice. Terms of higher order can be added without
changing the formal $\mathcal{O}(a_s^3)$ accuracy, but they can modify the limits discussed above. For
example, all residual PDFs in Eq.~(\ref{n3lo-LMO}) can be replaced by $\delta f^{(\le3)}_h$, which gives
\begin{equation}
\label{n3lo-NNLOresidual}
\begin{aligned}
\frac{F_h}{e_h^2}\bigg|_{\rm N^3LO}&\simeq
\left(a_s\mathcal{H}^{(1)}_{h,g}+a_s^2\mathcal{H}^{(2)}_{h,g}
+a_s^3\mathcal{H}^{(3)}_{h,g}\right)\otimes g
+\left(a_s^2\mathcal{H}^{(2)}_{h,l}+a_s^3\mathcal{H}^{(3)}_{h,l}\right)\otimes\Sigma\\
&+\left(c^{(0)}_{h,h}+a_s\,c^{(1)}_{h,h}+a_s^2\,c^{(2)}_{h,h}\right)
\otimes\delta f^{(\le3)}_h .
\end{aligned}
\end{equation}
The difference from Eq.~(\ref{n3lo-LMO}) starts at $\mathcal{O}(a_s^4)$. Near threshold, the terms with
$c^{(1)}_{h,h}$ and $c^{(2)}_{h,h}$ are suppressed by additional powers of $a_s$ in this form, so that
$F_h$ approaches the FFN result more rapidly. At $Q^2\gg m_h^2$, however, Eq.~(\ref{n3lo-NNLOresidual})
contains terms such as $a_s\,c^{(1)}_{h,h}\otimes\widetilde f^{(3)}_h$, whose logarithms are not
compensated by the FC terms. Equation~(\ref{n3lo-LMO}), in which the order of each residual PDF follows
from the power counting, is free of such terms. However, we numerically cross checked with \texttt{VHF} the differences between Eq.~(\ref{n3lo-LMO}) and~(\ref{n3lo-NNLOresidual}) and find that these are negligible.

\section{General structure of the approximate \texorpdfstring{$\mathcal{O}(\alpha_s^3)$}{O(as3)} coefficient functions}
\label{sec:approx-matching}

The massive coefficient functions $\widehat F^{(3)}_{h,b}$, with $b=g,l$, are not known
for arbitrary kinematics. Partial $\mathcal{O}(\alpha_s^3)$ results are constructed from
the information available in three kinematic regions, which are matched by smooth transition functions. The freedom in choosing the parameters regulating the behavior of such transition functions introduce uncertainties. The dependence on the scale $\mu$ follows from
renormalization-group invariance, so that only the part independent of
$\ln(\mu^2/m_h^2)$, which here we denote by the function $c_b$, must be approximated. The kinematics depends on the variables
\begin{equation}
\label{xi-eta}
\xi=\frac{Q^2}{m_h^2},\qquad
\eta=\frac{\hat s}{4m_h^2}-1,\qquad \hat s=Q^2\,\frac{1-z}{z},
\end{equation}
where $\hat s$ is the squared energy of the photon--parton system and $z$ is the partonic
momentum fraction. The variable $\xi$ measures how large the photon virtuality is compared
to the heavy-quark mass, and $\eta$ measures the distance from the production threshold at
$\eta=0$. The function $c_b$ is known, fully or in part, in three limits:
\begin{itemize}
\item \emph{Threshold}, $\hat s\to4m_h^2$ or $\eta\to0$. The heavy quarks are produced almost at rest, and
$c_b^{\rm thr}$ contains logarithms of the velocity $\beta=\sqrt{\eta/(1+\eta)}$ from
soft-gluon emission, and Coulomb terms in powers of $1/\beta$.
\item \emph{High scale}, $Q^2\gg m_h^2$ or $\xi\to\infty$ at fixed $z$. Terms suppressed by $m_h^2/Q^2$ are
neglected, and $c_b^{\rm hs}$ is obtained from the OMEs and the massless coefficient
functions.
\item \emph{High energy}, $\hat s\gg4m_h^2$ or $\eta\to\infty$ at fixed $\xi$, which
corresponds to small $z$. The function $c_b^{\rm he}$ contains the leading-logarithmic (LL)
term $z^{-1}\ln z$ and the next-to-leading-logarithmic (NLL) term $z^{-1}$, with their full
mass dependence. The LL term is known, and the NLL term must be estimated.
\end{itemize}
The last two limits overlap when both $\xi$ and $\eta$ are large. Their common part,
$c_b^{\rm ov}$, is the high-scale limit of $c_b^{\rm he}$ or, equivalently, the
high-energy limit of $c_b^{\rm hs}$.

The available approximations can be summarized by a general formula
\begin{equation}
\label{master-matching}
c_b(\xi,\eta)\simeq
w_{\rm thr}\,c_b^{\rm thr}+w_{\rm hs}\,c_b^{\rm hs}
+w_{\rm he}\,c_b^{\rm he}-w_{\rm ov}\,c_b^{\rm ov},
\end{equation}
where the smooth functions are represented by the weights $w_i(\xi,\eta)$ which select the appropriate limit in each region. The last term removes the contribution that is counted twice when the
high-scale and high-energy limits are added. The correct limits are recovered if the
weights satisfy
\begin{equation}
\label{weight-conditions}
\begin{aligned}
\eta\to0:&\quad w_{\rm thr}\to1,\quad w_{\rm hs},\,w_{\rm he},\,w_{\rm ov}\to0;\\
\xi\to\infty:&\quad w_{\rm hs}\to1,\quad w_{\rm he}-w_{\rm ov}\to0;\\
\eta\to\infty:&\quad w_{\rm he}\to1,\quad w_{\rm hs}-w_{\rm ov}\to0.
\end{aligned}
\end{equation}
The last two conditions apply away from threshold, where $w_{\rm thr}\,c_b^{\rm thr}$ is
subleading. Between the limits, the result depends on the choice of the weights, and this
freedom is part of the theoretical uncertainty.

The constructions in the literature correspond to different choices of the weights
and to different inputs for the unknown terms.

\paragraph{KLMV and ABMP.} In the construction of Ref.~\cite{Kawamura:2012cr} (KLMV), the
three limits are treated as independent and are matched on an equal footing. A function of
$\xi$ switches from the high-energy form at low $Q^2$ to the high-scale form at high $Q^2$,
with the transition at $\xi\approx4$. The high-energy contribution is thus switched off at
high scales, and no overlap term is needed. The NLL term is not derived but extrapolated to
low $\xi$, using the known high-scale limit as a constraint. The high-scale limit itself
relied on approximate three-loop OMEs $A^{(3)}_{hg}$ and $A^{(3)}_{hl}$.
Reference~\cite{Alekhin:2017kpj} (ABMP) retains this construction and improves its input: the
exact $A^{(3)}_{hl}$ is used, $A^{(3)}_{hg}$ is better constrained at small $z$, and the
coefficients of the NLL extrapolation are updated, which reduces the uncertainty at small
$z$. The exact $A^{(3)}_{hg}$ has since become
available~\cite{Ablinger:2024xtt,Ablinger:2025joi}.

\paragraph{Additive matching.} In the more recent construction of
Refs.~\cite{Laurenti:2021akt,Barontini:2026drp}, the high-scale and high-energy limits are
first combined into a single asymptotic limit,
\begin{equation}
\label{additive}
c_b^{\rm asy}=c_b^{\rm hs}+c_b^{\rm he}-c_b^{\rm ov}
=c_b^{\rm hs}+\left(c_b^{\rm he}-c_b^{\rm ov}\right),
\end{equation}
which is the high-scale result supplemented with the mass-suppressed terms that are enhanced
at small $z$. This expression is correct in both limits simultaneously, so that no function of
$Q^2$ is needed to switch off the high-energy contribution. A function of $\eta$ then
connects $c_b^{\rm asy}$ to the threshold region. The exact three-loop OMEs are used, and the
NLL term is approximated using small-$x$ resummation, including running-coupling
effects~\cite{Bonvini:2016wki,Bonvini:2017ogt,Bonvini:2018iwt}. This work also provides the
first approximation of the $\mathcal{O}(\alpha_s^3)$ massive coefficient functions for $F_L$.
The results are available in the public code \texttt{ADANI}~\cite{Laurenti:2021akt,Barontini:2026drp}.

\begin{table}[tb]
\centering
\renewcommand{\arraystretch}{1.5}
\begin{tabular}{lcccc}
\hline
Construction & $w_{\rm thr}$ & $w_{\rm hs}$ & $w_{\rm he}$ & $w_{\rm ov}$\\
\hline
KLMV~\cite{Kawamura:2012cr} and ABMP~\cite{Alekhin:2017kpj} & $1$ &
$[1-f(\xi)]\,\beta^{k}$ & $f(\xi)\,\beta^3$ & $0$\\
Additive matching (\textsc{Adani})~\cite{Laurenti:2021akt,Barontini:2026drp} & $1-D(\eta)$ &
$D(\eta)$ & $D(\eta)$ & $D(\eta)$\\
\hline
\end{tabular}
\caption{Weights that reproduce the two constructions of the gluon coefficient function when
inserted in Eq.~(\ref{master-matching}). The transition functions are
$f(\xi)=[1+e^{2(\xi-4)}]^{-1}$, which depends on $\xi=Q^2/m_h^2$, and
$D(\eta)=1-[1+(\eta/2)^{1.3}]^{-1}$, which depends on the distance from threshold. The exponent
is $k=1$ or $3$ depending on the variant. In KLMV and ABMP, the estimate of the unknown
threshold constant is multiplied by an additional factor $f(\xi)$.}
\label{tab:weights}
\end{table}

\paragraph{Comparison.} Table~\ref{tab:weights} compares the weights of the two constructions.
The matching is controlled mainly by $Q^2/m_h^2$ in the first case, and
by the distance from threshold in the second. For the same input $c_b^{\rm he}$, the first
choice of weights gives $c_b^{\rm he}+(1-f)(c_b^{\rm ov}-c_b^{\rm he})$ at high energy, so that
the last condition in Eq.~(\ref{weight-conditions}) is satisfied only at low $\xi$, where
$f\to1$. The remainder is suppressed by $m_h^2/Q^2$, and its effect is largest at intermediate
$Q^2$. At low $Q^2$, the two constructions differ at large $\eta$ because of the different
estimates of the NLL term. The uncertainties also differ. At high $Q^2$ and moderate $\eta$,
the uncertainty of Ref.~\cite{Barontini:2026drp} is larger and thus more conservative. It is
dominated by the unknown constant term of the threshold expansion, of relative order
$\beta^0$, which is estimated with a Pad\'e approximant and varied by 100\%. In the KLMV
construction, the same term is suppressed at high $Q^2$ by the factor $f(\xi)$, which leads to
a narrower band. The variation of the NLL term contributes mainly at high energy.

\paragraph{Implementation.} We have implemented both constructions in two independent codes.
The first, \texttt{DragonWell} (new default framework for CTEQ-TEA global PDF analyses), uses the KLMV and ABMP results as implemented in
\texttt{OpenQCDrad}~\cite{Alekhin:2017kpj}, matched at large $Q$ to the exact high-scale results of the code \texttt{Wils3HQF2}~\cite{Ablinger:2025awb} using the \texttt{Hoppet-v2}~\cite{Karlberg:2025hxk} PDF evolution. The second, \texttt{Virtual Hadron
Factory} (\texttt{VHF})~\cite{Sharma:vhf, Sharma:2025uqu}, uses the coefficient functions of \texttt{ADANI} and the PDF evolution from \texttt{Apfel++}~\cite{Bertone:2013vaa,Bertone:2017gds}. The two codes have
been cross-checked against each other and are in very good agreement. We have also verified that the high-scale limit of \texttt{ADANI} is in very good agreement with \texttt{Wils3HQF2} at large $Q$. The predictions shown in
Sec.~\ref{Pheno-results} are obtained with \texttt{VHF}, and \texttt{DragonWell} is used as an independent check.

\section{Phenomenological Results}
\label{Pheno-results}

In this section, we illustrate a phenomenological realization of the SACOT-$\chi$ scheme at pN$^3$LO using the charm structure functions $F_{2,c}$ and $F_{L,c}$. These are computed with the \texttt{VHF} code. To focus on the heavy-quark treatment rather than on a specific PDF determination, we use the Les Houches model input~\cite{Giele:2002hx,Dittmar:2005ed} already adopted in Sec.~\ref{sec:residual-PDFs}. PDFs are evolved at N$^3$LO with \texttt{Apfel++}~\cite{Bertone:2013vaa,Bertone:2017gds}, and we set
$\mu_R=\mu_F=Q$.

\begin{figure}[tb]
\centering
\includegraphics[width=0.49\linewidth]{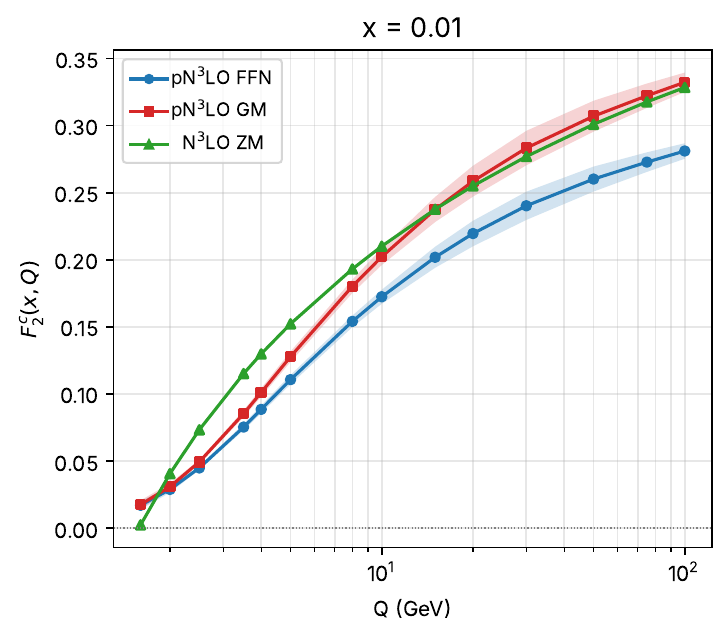}\hfill
\includegraphics[width=0.49\linewidth]{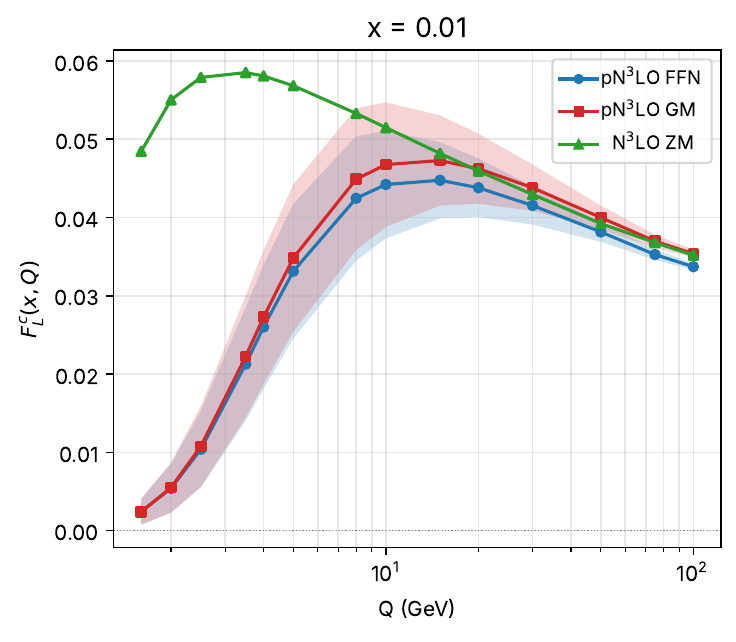}
\caption{Charm structure functions $F_{2,c}$ (left) and $F_{L,c}$ (right) at $x=0.01$ as functions of $Q$, in the FFN and GMVFN (GM) schemes at pN$^3$LO and in the ZM scheme at N$^3$LO. The predictions are obtained with \textsc{VHF} and the Les Houches toy model
input~\cite{Dittmar:2005ed}: $Q_0=1.0$~GeV, $m_c^{(pole)}=1.45$~GeV,
$m_b^{(pole)}=4.75$~GeV, $\alpha_s(M_Z)=0.118$, with $\mu_R=\mu_F=Q$. The FFN band is the
uncertainty of the approximate ${\cal O}(\alpha_s^3)$ massive coefficient functions provided by \texttt{ADANI}~\cite{Barontini:2026drp}; the GM band is its propagation to the GMVFN scheme.}
\label{fig:F2c-FLc}
\end{figure}

Figure~\ref{fig:F2c-FLc} compares the GMVFN predictions for $F_{2,c}$ and $F_{L,c}$ at $x=0.01$ with those of the fixed-flavor-number (FFN) and zero-mass (ZM) schemes, as functions of $Q$. The ZM result is genuine N$^3$LO, since the massless coefficient functions are known through ${\cal O}(\alpha_s^3)$. The FFN and GMVFN results are pN$^3$LO, because both depend on the approximate ${\cal O}(\alpha_s^3)$ massive coefficient functions discussed in Sec.~\ref{sec:approx-matching}. The band on the FFN curve corresponds to the uncertainty of the DIS ${\cal O}(\alpha_s^3)$ massive coefficient functions discussed in Ref.~\cite{Barontini:2026drp} and implemented in the \texttt{ADANI} code.
This uncertainty propagates to the GMVFN scheme result through the FC terms. The bands do not include scale, PDF, $\alpha_s$, or mass variations.

The GMVFN result for $F_{2,c}$ interpolates between the two limits as expected from the construction of Sec.~\ref{sec:Fheavy}: close to threshold it converges to the FFN result while as $Q$ increases, it moves toward the ZM one and the convergence happens well within the uncertainty induced by the ${\cal O}(\alpha_s^3)$ massive coefficient functions. 

The uncertainty due to incomplete ${\cal O}(\alpha_s^3)$ terms is larger for $F_{L,c}$ because its perturbative expansion starts at ${\cal O}(\alpha_s)$. At low and intermediate $Q$, the present knowledge of the ${\cal O}(\alpha_s^3)$ massive coefficient functions therefore limits
the prediction for $F_{L,c}$ much more than that for $F_{2,c}$.

\subsection{Dependence on the rescaling variable and on the mass definition}

The choice of the rescaling variable in the FE and subtraction terms is not unique, and different
choices differ by terms beyond the accuracy of the calculation. The dependence on this choice
therefore tests the perturbative stability of the scheme near threshold and above. To study it, we use the
generalized rescaling variable $\zeta$ of Refs.~\cite{Nadolsky:2009ge,Guzzi:2011ew}, defined implicitly by
\begin{equation}
\label{zeta}
x=\frac{\zeta}{1+\zeta^{\lambda}\,\left(4m_c^2/Q^2\right)},
\end{equation}
where $\lambda\geq0$ is a real parameter. For $\lambda=0$, $\zeta=\chi$ and the SACOT-$\chi$ scheme is recovered, while as $\lambda$ increases ($\lambda\rightarrow \infty$), $\zeta$ converges to $x$, which corresponds to the SACOT scheme without rescaling.

\begin{figure}[tbp]
\centering
\includegraphics[width=0.49\linewidth,page=1]{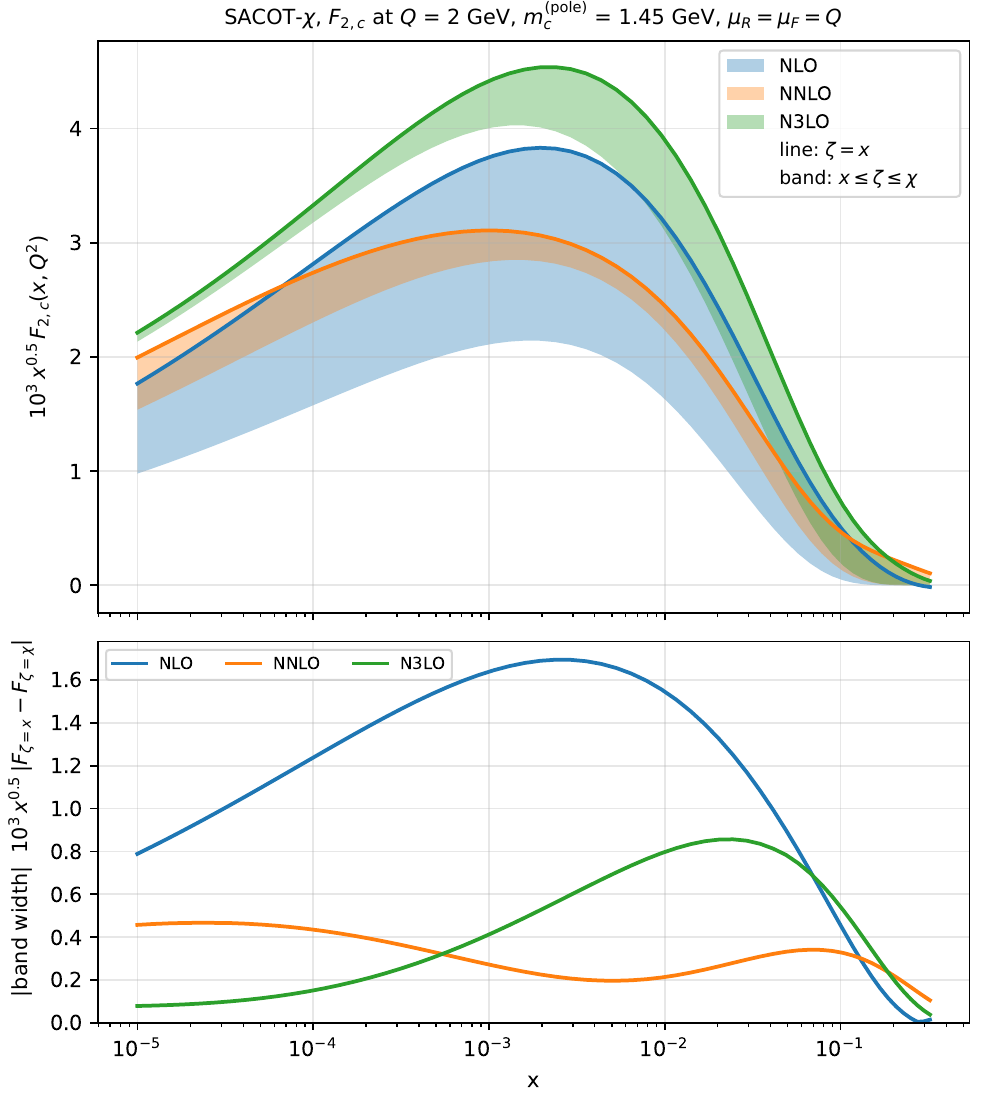}\hfill
\includegraphics[width=0.49\linewidth,page=1]{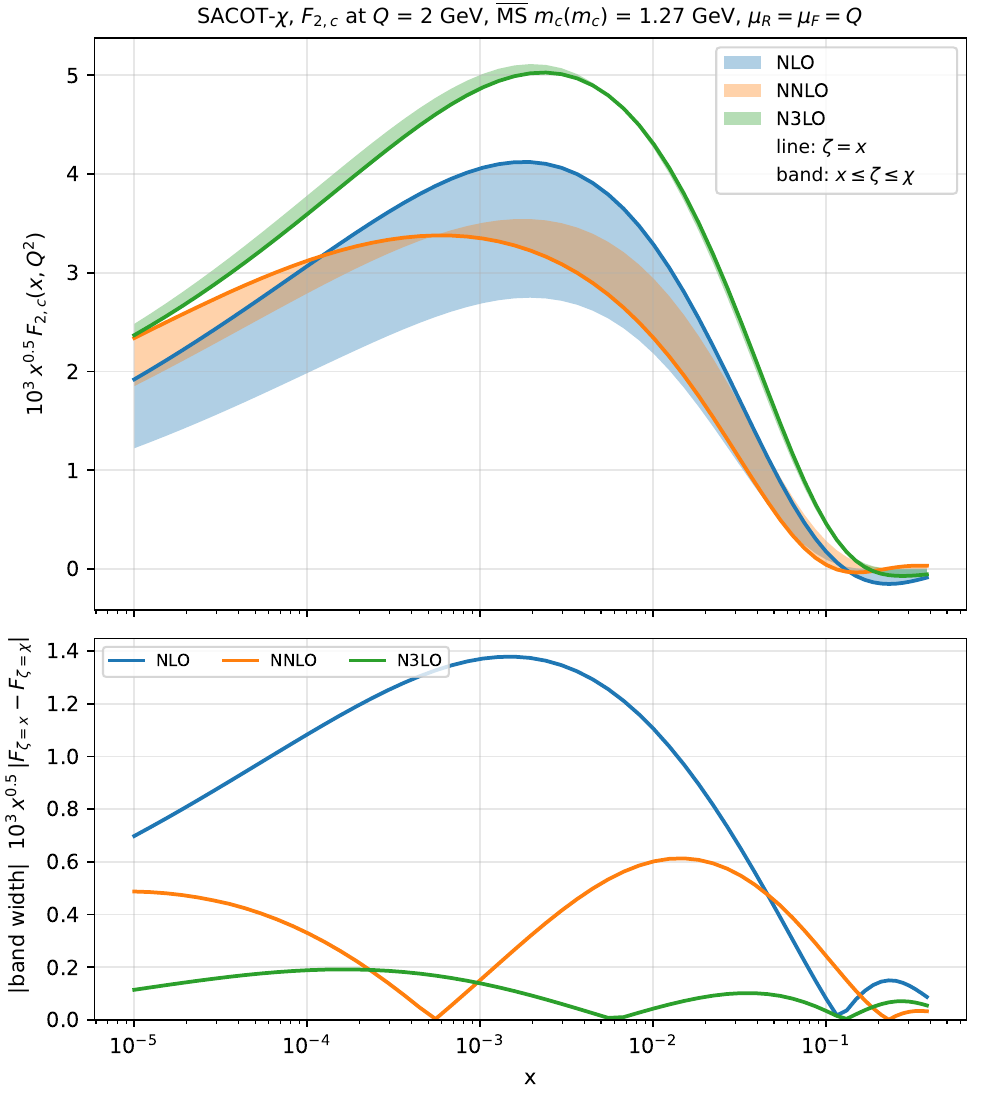}
\caption{Dependence of $F_{2,c}$ on the rescaling variable $\zeta$ of Eq.~(\ref{zeta}) at $Q=2$~GeV for the charm-quark pole mass $M_c=1.45$~GeV (left) and the $\overline{\rm MS}$ mass
$\overline{m}_c(\overline{m}_c)=1.27$~GeV (right). Results are shown at NLO, NNLO, and pN$^3$LO. The solid lines
correspond to $\lambda=\infty$ ($\zeta=x$), and the bands extend to $\lambda=0$ ($\zeta=\chi$). The lower panels show the absolute width of the bands. The predictions are obtained with \textsc{VHF} and the Les Houches toy model PDFs, evolved with
\texttt{Apfel++}.}
\label{fig:F2c-chi-dep}
\end{figure}

Figure~\ref{fig:F2c-chi-dep} shows this behavior for $F_{2,c}$ at NLO, NNLO, and pN$^3$LO, which is plotted as a function of $x$ at $Q=2$ GeV. The case of the charm-quark pole mass $m_c=1.45$~GeV and that of the $\overline{\rm MS}$ mass
$\overline{m}_c(\overline{m}_c)=1.27$~GeV are illustrated. The solid lines correspond to $\lambda=\infty$, and each band spans the difference between the results with $\lambda=\infty$ $(\zeta=x)$ and $\lambda=0$ $(\zeta=\chi)$, whose magnitude is shown in the
lower panels.

With the pole mass, the dependence on $\lambda$ decreases considerably from NLO to NNLO, but it does not
decrease uniformly at the next order. The pN$^3$LO band is narrower than the
NNLO one for $x \lesssim 10^{-3}$, but wider at larger $x$. 

Using the $\overline{\rm MS}$ mass definition for the quark masses, the dependence on $\lambda$ is strongly reduced at pN$^3$LO and this shows an improvement in the perturbative stability of the calculation. The perturbative stability of the DIS structure functions for $c$ and $b$ production was previously studied in Ref.~\cite{Alekhin:2010sv}. 

The dependence on $\lambda$ does not estimate the full effect of the missing higher orders. The ${\cal O}(\alpha_s^3)$ corrections are sizable for both mass definitions near the threshold where large corrections
are expected, because $\alpha_s$ is large and the cross section is sensitive to the threshold and high-energy limits of the massive coefficient functions.

\section{Conclusions}
\label{Conclusions}

We have extended the SACOT-$\chi$ GMVFN scheme for neutral-current DIS to partial N$^3$LO accuracy in QCD. The construction combines the massless coefficient functions and the
single-mass heavy-quark OMEs through $\mathcal{O}(\alpha_s^3)$, both known exactly, with approximate
$\mathcal{O}(\alpha_s^3)$ massive coefficient functions in the flavor-creation channels. The latter are the only source of the ``partial'' accuracy of the heavy-quark component $F_h$.

We have derived the complete set of coefficient functions for $F_h$ and for the light-quark component $F_l$
with the coupling and all PDFs defined in the $(N_f+1)$-flavor scheme. 

The flavor-excitation and subtraction terms have been combined using residual heavy-quark PDFs, which are universal quantities that can be tabulated together with the PDFs. This simplifies the implementation and makes the cancellation of these terms near threshold explicit, improving the numerical accuracy. The residual charm PDF decreases with each additional order over the whole range of $x$ studied, and the conversion of the OMEs to $N_f+1$ flavors improves this convergence at large $Q$.

We presented phenomenological results for the charm structure functions $F_{2,c}$ and $F_{L,c}$ and have shown
very good convergence of the SACOT-$\chi$ GMVFN scheme results to the FFN scheme close to threshold, and to the ZM one at high $Q$.

The approximation of the $\mathcal{O}(\alpha_s^3)$ massive coefficient functions introduces a non-negligible source of theory uncertainty in the DIS structure functions which must be consistently taken into account in PDF precision determinations through global QCD analyses at $\mathcal{O}(\alpha_s^3)$. 

We observed that the use of the $\overline{\rm MS}$ charm mass reduces the dependence of $F_{2,c}$ on the rescaling variable at pN$^3$LO. The $\mathcal{O}(\alpha_s^3)$ corrections to $F_{2,c}$ nevertheless remain large close to threshold with both mass definitions. The exact mass dependence of the $\mathcal{O}(\alpha_s^3)$ coefficient functions is therefore needed to reach full N$^3$LO accuracy in this region. The two-mass contributions to the OMEs, neglected here, will also be included in future work.

A preliminary determination of the CT25 PDFs at pN$^3$LO, CT25pN3LOprel, in which neutral-current DIS is evaluated at pN$^3$LO and all other cross sections in the baseline at NNLO, was presented in Ref.~\cite{Guzzi:2026ktp}. In a forthcoming companion paper, we will present the results of the full CT25pN3LO global analysis, together with a more extensive study of the scale dependence at N$^3$LO. That study will complement
the uncertainties considered here, which do not include variations of the renormalization and factorization scales.

\begin{acknowledgements}
The authors acknowledge the use of Anthropic’s Sonnet, Opus and Fable, and Open AI’s Astra class models to check and improve the language in several parts of the manuscript, and for checking some of the equations which the authors have independently obtained. The authors are solely responsible for the content, interpretations, and conclusions.

The authors thank Amanda Cooper-Sarkar, participants of the PDF4LHC meetings and the CTEQ-TEA colleagues, for discussions. 

MG would like to thank Marco Bonvini and Tom Cridge for various discussions on the approximate DIS Wilson coefficients at N$^3$LO, and Johannes Bl\"umlein for correspondence. 

The work of MG is partially supported by the U.S. National Science Foundation (NSF) under Grant No. PHY-2412071. 
The work at Michigan State University was partly supported by the U.S. Department of Energy (DOE), Office of Science, Office of High Energy Physics under Award DE-SC0026593, by the U.S.
NSF under Grant No. PHY-2310291, and by the Wu-Ki Tung Endowed Chair in particle physics.
This work was supported in part through computational resources and services provided by the
Institute for Cyber-Enabled Research at Michigan State University, and used the high-performance
computing resource from the Kennesaw State University HPC clusters.
\end{acknowledgements}

\bibliographystyle{utphys}
\bibliography{ref}

\end{document}